\documentclass{article}
\usepackage[T1]{fontenc}
\usepackage[utf8]{inputenc}
\usepackage{microtype}
\usepackage{graphicx}
\usepackage{booktabs}
\usepackage{array,tabularx,adjustbox}
\usepackage{hyperref}
\usepackage{xurl}
\usepackage[preprint]{icml2026}
\usepackage{placeins}
\usepackage{needspace}
\usepackage{dblfloatfix}
\usepackage{amsmath,amssymb,mathtools,amsthm}
\newtheorem{theorem}{Theorem}
\newtheorem{proposition}[theorem]{Proposition}
\newtheorem{lemma}[theorem]{Lemma}
\newtheorem{corollary}[theorem]{Corollary}
\hypersetup{hidelinks,pdfsubject={Research preprint}}
\newcommand{\paperdisplay}[1]{\[\adjustbox{max width=\linewidth}{\(\displaystyle #1\)}\]}
\icmltitlerunning{HieraPG: Hierarchical Point-Group Experts for Precise Equivariant Crystal Property Prediction}
\newcommand{\affustc}{University of Science and Technology of China, Hefei 230026, China}
\newcommand{\affustcsz}{Suzhou Institute for Advanced Research, University of Science and Technology of China, Suzhou 215123, China}
\begin{document}
\twocolumn[
\icmltitle{HieraPG: Hierarchical Point-Group Experts for Precise Equivariant Crystal Property Prediction}
\begin{icmlauthorlist}
\icmlauthor{Mingzhe Xuan}{ustc}
\icmlauthor{Qiangqiang Gu}{ustc,sz}
\end{icmlauthorlist}
\icmlaffiliation{ustc}{\affustc}
\icmlaffiliation{sz}{\affustcsz}
\icmlcorrespondingauthor{Qiangqiang Gu}{guqq@ustc.edu.cn}
\vskip 0.3in
]
\printAffiliationsAndNotice{}
\raggedbottom

\begin{abstract}

Neumann's principle links crystal symmetry to tensor properties, motivating equivariant representations for crystal property prediction. Existing equivariant models commonly share \(O(3)\) features across crystals. Recent point-group-equivariant approaches resolve these features into finer symmetry channels, but relationships among different point groups remain implicit. We introduce HieraPG, a hierarchical architecture that explicitly organizes point-group-equivariant experts by group--subgroup relations and combines their transformations with a shared \(O(3)\)-equivariant backbone. A geometry-conditioned router aggregates current-group and ancestor experts to enable sharing across related crystal classes, and we prove point-group equivariance of the experts and end-to-end \(O(3)\) equivariance of the model. Compared with the strongest baseline for each task, HieraPG reduces mean absolute error by 16.07\%, 6.35\%, and 5.56\% on electronic dielectric tensors, elastic stiffness, and Born effective charges, respectively. Further ablations support the contributions of point-group feature processing, ancestor sharing, and geometry-conditioned routing. We also extend additional applications to ionic dielectric response and phonon density of states.

\end{abstract}

\section{Introduction}\label{introduction}

\begin{figure*}[!t]
\centering
\includegraphics[width=\linewidth,height=0.70\textheight,keepaspectratio]{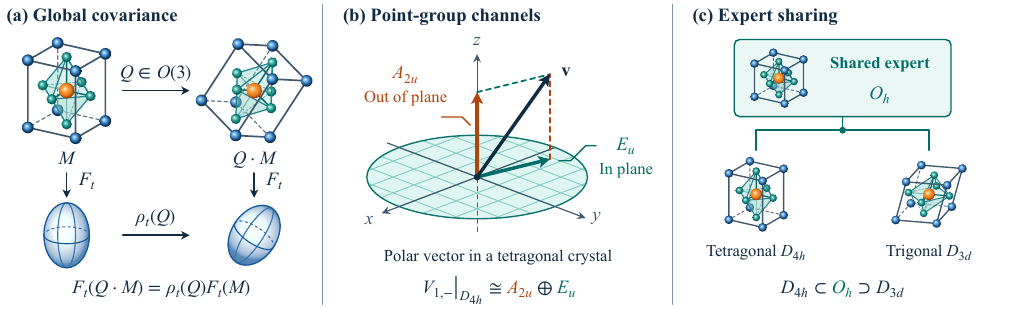}
\caption{Global equivariance, point-group resolution, and hierarchical sharing.
(a) A second-order tensor transforms covariantly under an orthogonal
change of frame. (b) Restricting the polar-vector representation \(1o\)
to \(D_{4h}\) resolves the in-plane \(E_u\) and axial \(A_{2u}\)
channels. (c) The chain \(O_h\supset D_{4h}\supset D_{2h}\) illustrates
shared and symmetry-specific degrees of freedom in dielectric tensors
\citep{nye1985crystals, aroyo2016tables}.}
\label{fig:source-1}
\end{figure*}

Property prediction, aiming to estimate the physical properties of materials based on their atomic structure, is a fundamental task in materials science and highly important in material filtering and design \citep{butler2018machine}. Ab initio methods like density functional theory (DFT) \citep{hohenberg1964density, kohn1965selfconsistent} can predict the properties of materials by iteratively solving the Schrödinger equation for the electronic structure of the system. However, the computational cost of these methods, especially for large atomic systems, can be extremely high \citep{butler2018machine}. Therefore, end-to-end machine learning (ML) methods, which inherently models a crystal structure with a graph and learns physical laws from provided datasets, have been proposed to overcome the challenge, and have shown great capability in high-throughput material filtering \citep{butler2018machine}.

Ordinary invariant graph neural networks (GNNs) \citep{xie2018cgcnn, chen2019megnet} are not sufficient to embed the symmetry of crystal structures, which is crucial for accurate property prediction, especially tensor property prediction (e.g.~dielectric tensor, elastic tensor) according to Neumann's principle \citep{nye1985crystals}. Therefore, equivariant graph neural networks (EGNNs) \citep{thomas2018tensor, geiger2022e3nn} have been proposed, where features transform consistently with rotations and reflections of the input structure.

Most existing equivariant GNNs utilize equivariant geometric features according to the rotation group \(SO(3)\) or the rotation-and-reflection group \(O(3)\) \citep{thomas2018tensor, geiger2022e3nn, batatia2022mace}. These representations provide a common transformation law across coordinate frames. Crystal symmetry offers a complementary resolution: a crystal's point group (PG) consists of the linear parts of its symmetry operations, and restricting an \(O(3)\) representation to that group decomposes its channels according to the crystal's discrete symmetries, which achieves a more fine-grained representation \citep{serre1977representations, heilman2026pointgroup}. For homogeneous response tensors, lattice translations act trivially. Their symmetry constraints are therefore described by the PG, which is isomorphic to the space group (SG) modulo its translation subgroup \citep{aroyo2016tables, nye1985crystals}. Figure~\ref{fig:source-1} illustrates global coordinate covariance, point-group channel resolution, and sharing along group--subgroup relations. However, previous works \citep{heilman2026pointgroup} consider different point groups separately, and that leads to a question:
{
\setlength{\fboxsep}{5pt}
\setlength{\fboxrule}{0.4pt}
\begin{center}
\fbox{\parbox{0.90\linewidth}{\centering\itshape
how to explicitly describe the relationship between different point groups in the model ?
}}
\end{center}
}

We propose \emph{HieraPG}, a hierarchical architecture of point-group experts, where each expert is a learnable feature-processing module whose transformations respect an assigned point group. A shared \(O(3)\)-equivariant backbone encodes the periodic structure, and the experts process its features at different symmetry resolutions. Higher-symmetry experts supply transformations shared across related classes, while lower-symmetry experts accommodate the additional freedom associated with symmetry reduction. Figure~\ref{fig:source-1} illustrates global coordinate covariance, point-group channel resolution, and sharing along group--subgroup relations. A geometry-conditioned router assigns mixture weights along group--subgroup chains. Restoring expert outputs to a common equivariant feature space enables their fusion with the global representation. We evaluate this design on dielectric tensors, elastic stiffness tensors, and Born effective charges, together with controlled architectural comparisons. Relative to the strongest baseline for each task, HieraPG reduces mean absolute error (MAE) by 16.07\%, 6.35\%, and 5.56\% on electronic dielectric tensors, elastic stiffness, and Born effective charges, respectively. We also conduct detailed ablation studies to validate the effectiveness of each component in our architecture. Additional results for \hyperref[ionic-dielectric-performance]{ionic dielectric tensors} and \hyperref[phonon-density-of-states]{phonon density of states} are presented in the appendix.

\begin{figure*}[!t]
\centering
\includegraphics[width=\linewidth,height=0.70\textheight,keepaspectratio]{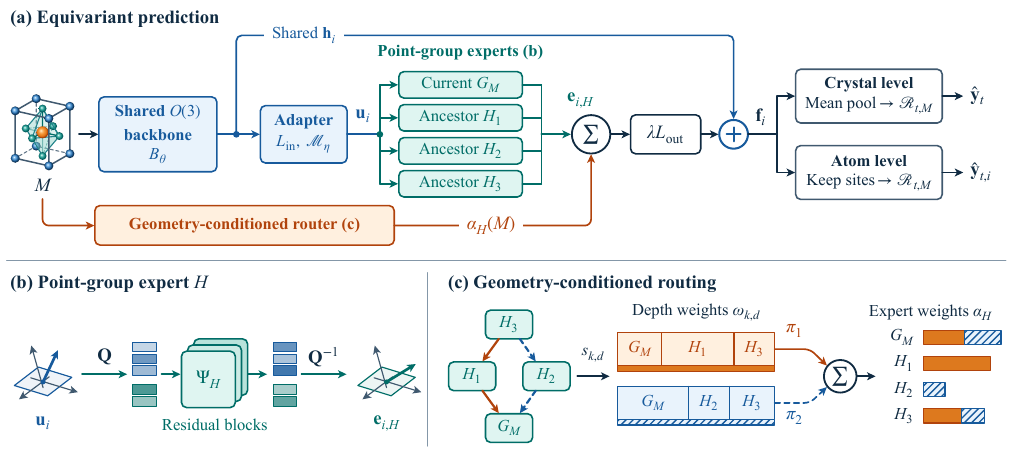}
\caption{HieraPG architecture. A shared \(O(3)\)-equivariant backbone supplies
node features to point-group experts in the standard frame. Basis
transformations resolve point-group channels, and the expert outputs are
restored to a common frame before weighted aggregation and residual
fusion. The geometry-conditioned router assigns expert weights along
group--subgroup chains.}
\label{fig:source-2}
\end{figure*}

\section{Related Work}\label{related-work}

\subsection{Equivariant Graph Neural Networks}\label{equivariant-graph-neural-networks}

Rotations and reflections change the numerical components of geometric features and tensor responses, motivating networks whose feature transformations preserve the corresponding geometric relations. Equivariance can be implemented through local coordinate frames \citep{du2022frames}, coupled scalar and vector features \citep{schutt2021painn}, or coordinate canonicalization \citep{hua2026canonicalization}. A widely used approach organizes features into irreducible representations of \(SO(3)\) or \(O(3)\) and combines them through equivariant tensor products, providing a systematic construction for directional features and many-body interactions \citep{thomas2018tensor, geiger2022e3nn, batatia2022mace}. Point-group-adapted networks further resolve these features into channels associated with discrete crystal symmetries \citep{heilman2026pointgroup}. Our work organizes this finer feature resolution across symmetry classes through a hierarchy of point-group-equivariant experts while preserving end-to-end \(O(3)\) equivariance.

\subsection{Tensor Property Prediction via Machine Learning}\label{tensor-property-prediction-via-machine-learning}

Tensor properties encode the directional response of a material to electric fields or mechanical perturbations. Their prediction involves coupled components, task-specific index symmetries, and crystallographic constraints, with anisotropy carrying information beyond scalar averages \citep{nye1985crystals}. Machine learning has progressed from symmetry-adapted tensor kernels for atomistic responses \citep{grisafi2018symmetry} to neural models that predict complete tensors directly from structures. ETGNN learns invariant coefficients for tensor expansions built from local edge directions, with applications to Born effective charges, dielectric response, and piezoelectricity \citep{zhong2023etgnn}. MatTen predicts full elasticity tensors across all seven crystal systems \citep{wen2024matten}, while GMTNet incorporates space-group information and symmetry enforcement into crystal tensor prediction \citep{yan2024gmtnet}. Atom-resolved Born effective charge models extend this scope to site-dependent responses \citep{kutana2025born}, and CEITNet develops Cartesian local-environment many-body coupling for high-order tensor outputs \citep{jin2026ceitnet}. These advances make tensor prediction a useful setting for studying how representations capture crystal symmetry and anisotropic response. We evaluate HieraPG on dielectric tensors, elastic stiffness, and Born effective charges to examine symmetry-organized learning across tensor orders, crystal classes, and crystal- versus atom-level outputs.

\section{Method}\label{hierapg}

\subsection{Problem Definition}\label{problem-definition}

We represent a periodic crystal with \(N\) atoms by \(M=(A,P,L)\), where \(A=(a_i)_{i=1}^N\) gives atomic numbers, \(P=[\mathbf p_1,\ldots,\mathbf p_N]\in\mathbb R^{3\times N}\) contains Cartesian positions, and \(L\in\mathbb R^{3\times3}\) has lattice vectors as columns. Its crystallographic point group \(G_M\subset O(3)\) consists of the linear parts of its space-group operations. For task \(t\), \(F_t\) predicts a crystal-level response in \(\mathcal Y_t\) or an atom-resolved collection in \(\mathcal Y_t^N\), where \(\mathcal Y_t\) is the space of an individual response. Crystal-level predictions are invariant to atom reordering, whereas atom-resolved predictions follow the same reordering.

For \(g=(Q,\mathbf t)\), with \(Q\in O(3)\) and \(\mathbf t\in\mathbb R^3\), we write \(g\cdot M=(A,QP+\mathbf t\mathbf 1_N^{\mathsf T},QL)\), where \(\mathbf 1_N\) is the length-\(N\) vector of ones. The predictor satisfies
\paperdisplay{
F_t(g\cdot M)=\rho_t(Q)F_t(M).
}
Here \(\rho_t(Q)\) is the target tensor action, applied sitewise for atom-resolved outputs and equal to the identity for scalar channels. Appendix~\ref{preliminaries} details the periodic geometry and crystal-symmetry background.

\subsection{Architecture Overview}\label{overview}

The main architecture of HieraPG is illustrated in Figure~\ref{fig:source-2}, which consists of a shared \(O(3)\)-equivariant backbone, point-group-equivariant experts, and geometry-conditioned hierarchical routing. The backbone supplies common structural features. Each expert resolves these features into the irreducible channels of its point group, while the router assigns weights to experts along group--subgroup chains according to the input geometry. Expert outputs are restored to a common equivariant feature space and fused with the global representation. The hierarchy organizes parameter sharing and feature aggregation across experts.

\subsection{Shared Equivariant Representation}\label{shared-equivariant-representation}

We construct a periodic graph from atomic descriptors and relative displacement vectors \(\mathbf d_{ij}=\mathbf p_j+L\mathbf n_{ij}-\mathbf p_i\), where \(\mathbf n_{ij}\in\mathbb Z^3\) selects a periodic image of atom \(j\). A shared equivariant backbone \(\mathcal B_\theta\), parameterized by \(\theta\), produces node features in a representation space \(\mathcal V_g\), also called its feature carrier:
\paperdisplay{\begin{gathered}
\mathbf h_i=\mathcal B_\theta(M)_i\in\mathcal V_g, \\
\mathcal V_g=\bigoplus_{\ell,p}m^g_{\ell,p}V_{\ell,p},
\end{gathered}}
where \(V_{\ell,p}\) is an \(O(3)\) irreducible representation of angular degree \(\ell\) and inversion parity \(p\), and \(m^g_{\ell,p}\) counts its copies. This common representation supplies all point groups with a shared structural encoding and provides a direct path to the prediction head.

The expert branch uses a carrier \(\mathcal V_e\) with its own irrep multiplicities. An equivariant linear map \(L_{\mathrm{in}}:\mathcal V_g\to\mathcal V_e\) aligns the representations. A shared residual message-passing module, the Adapter, then combines neighbors \(\mathcal N(i)\) with node \(i\) using an operator \(\mathcal M_\eta\) parameterized by \(\eta\) and a learned scalar \(\zeta\):
\paperdisplay{\begin{gathered}
\mathbf v_i=L_{\mathrm{in}}\mathbf h_i, \\
\mathbf u_i=\mathbf v_i+\tanh(\zeta)\,
\mathcal M_\eta\!\left(\mathbf v_i,
\{\mathbf v_j,\mathbf d_{ij}\}_{j\in\mathcal N(i)}\right).
\end{gathered}}
The message operator combines neighboring features with spherical harmonics of the edge directions through equivariant tensor products and distance-dependent radial weights \citep{thomas2018tensor, geiger2022e3nn}. Initializing \(\zeta=0\) gives an identity residual path and allows the Adapter to learn additional geometric processing during training \citep{bachlechner2021rezero}. All experts receive these shared adapted features, separating common geometric computation from point-group-specific transformations.

\subsection{Point-Group-Equivariant Experts}\label{point-group-equivariant-experts}

\textbf{Symmetry-adapted features.} Let \(\rho_e\) denote the \(O(3)\) representation on \(\mathcal V_e\). Restricting this representation to a crystallographic point group \(H\) yields
\paperdisplay{\begin{gathered}
\left.\mathcal V_e\right|_H
\cong\bigoplus_{\mu\in\widehat H}m_{H,\mu}W_{H,\mu}, \\
D_H(q)=S_H\rho_e(q)S_H^{-1}, \quad q\in H,
\end{gathered}}
where \(W_{H,\mu}\) are point-group irreducible representation spaces and \(S_H\) is the corresponding orthogonal change of basis. Appendix \hyperref[construction-of-basis-transformation-matrices]{Construction of Basis Transformation Matrices} gives its construction. This decomposition exposes symmetry channels within an angular-momentum multiplet and identifies compatible channels across multiplets. For example, under the tetragonal point group \(D_{4h}\), a polar vector separates into a one-dimensional out-of-plane component labeled \(A_{2u}\) and a two-dimensional in-plane component labeled \(E_u\) \citep{nye1985crystals, aroyo2016tables}. Point-group experts can therefore parameterize directional responses at the resolution of the crystal symmetry.

\textbf{Expert computation.} Each expert contains residual blocks operating in the symmetry-adapted basis. Starting from a trainable matrix \(W_H\) and bias \(\mathbf b_H\), we obtain an \(H\)-equivariant linear map and an invariant bias by averaging over the orthogonal representation \(D_H\) \citep{serre1977representations}:
\paperdisplay{\begin{gathered}
\overline W_H=\frac{1}{|H|}\sum_{q\in H}
D_H(q)W_HD_H(q)^{\mathsf T}, \\
\overline{\mathbf b}_H=\frac{1}{|H|}\sum_{q\in H}D_H(q)\mathbf b_H.
\end{gathered}}
A block updates a symmetry-adapted feature vector \(\mathbf a\) as
\paperdisplay{
\mathbf a'=\mathbf a+
\Gamma_H\!\left(\overline W_H\mathbf a+\overline{\mathbf b}_H\right).
}
Here \(\Gamma_H\) applies the sigmoid linear unit (SiLU) \citep{elfwing2018silu} to trivial one-dimensional copies, whose values are unchanged by all group operations. For each nontrivial copy, it multiplies the feature by a scalar gate computed from that copy's Euclidean norm \citep{thomas2018tensor, geiger2022e3nn}. Together, the averaged linear maps and copywise nonlinearities preserve \(H\)-equivariance. The expert retains both trivial and nontrivial representation channels, providing a structured feature transformation for subsequent fusion.

\textbf{Coordinate alignment.} A crystallographic standardization map \(R_M\in O(3)\) expresses features in the frame used to define the point-group representations \citep{togo2024spglib}. Let \(\Psi_H\) denote the composition of expert \(H\)'s residual blocks in the symmetry-adapted basis. We apply it in the standard frame and restore its output to the input frame:
\paperdisplay{\begin{gathered}
\mathbf e_{i,H}(M)=
\rho_e(R_M)^{-1}S_H^{-1}
\Psi_H\!\left(S_H\rho_e(R_M)\mathbf u_i\right), \\
\mathbf e_H(M)=\frac{1}{N}\sum_{i=1}^{N}\mathbf e_{i,H}(M).
\end{gathered}}
The representation matrices include parity, so rotations and reflections are handled within the same interface. Coordinate restoration places all expert outputs in a common carrier before aggregation. Appendix \hyperref[proof-of-equivariance]{Proof of Equivariance} establishes the point-group equivariance of each expert and the end-to-end transformation law.

\subsection{Hierarchical Routing and Fusion}\label{hierarchical-routing-and-fusion}

\textbf{Group--subgroup organization.} For each crystal, we construct a directed acyclic graph of admissible point-group inclusions rooted at its current group \(G_M\). Its maximal upward chains $C_k(M)$ have the form
\paperdisplay{
G_M=H_{k,0}\subset H_{k,1}\subset\cdots\subset H_{k,D_k},
\quad k=1,\ldots,K_M.
}
Here \(K_M\) is the number of chains, \(D_k\) is the number of group-inclusion edges in chain \(k\), and \(H_{k,d}\) is its group at depth \(d\). The active expert set \(\mathcal A(M)\) is the union of the groups along these chains. An expert is shared by every crystal and every path that selects its point group. The hierarchy thus connects specialization at the current symmetry with reusable transformations associated with candidate higher symmetries. All experts operate on the shared adapted node features; the chains organize their aggregation.

\textbf{Geometry-conditioned compatibility.} A cover edge \(e=(H^+\to H^-)\) connects a parent group \(H^+\) to a child \(H^-\) with no intermediate admissible group. It introduces operations from \(H^+\) beyond those in the embedded child group. We measure their compatibility with the crystal using the periodic graph geometry. For each added operation, rotated edge vectors are optimally matched to the original vectors within ordered species-pair blocks \citep{kuhn1955assignment}. The root-mean-square matching discrepancy, minimized over allowed child embeddings, defines a nonnegative residual \(r_e(M)\). This statistic relates expert selection to the same local geometry used by the prediction backbone. Appendix \hyperref[invariance-of-hierarchical-routing]{Invariance of Hierarchical Routing} specifies the matching cost and proves its invariance to an external change of frame.

A positive scale \(\sigma_e=\operatorname{softplus}(s_e)+\sigma_{\min}\), with learned scalar \(s_e\) and fixed floor \(\sigma_{\min}>0\), converts this discrepancy into a dimensionless energy and a compatibility score:
\paperdisplay{\begin{gathered}
E_e(M)=\left(\frac{r_e(M)}{\sigma_e}\right)^2, \\
s_e^{\mathrm{comp}}(M)=\exp[-E_e(M)].
\end{gathered}}
The edge scales are shared across crystals, allowing the task loss to calibrate sensitivity to each symmetry relation. Geometric residuals are computed during preprocessing; the scales and prediction modules are optimized jointly.

\textbf{Within-chain aggregation.} Let \(e_{k,d}\) be the edge connecting \(H_{k,d}\) to \(H_{k,d-1}\), and write its compatibility as \(s_{k,d}=s_{e_{k,d}}^{\mathrm{comp}}(M)\). Traversing edges from the current group upward, we allocate weights by
\paperdisplay{\begin{gathered}
\omega_{k,d}=s_{k,d}\prod_{j=1}^{d-1}(1-s_{k,j}), \quad 1\le d\le D_k, \\
\omega_{k,0}=\prod_{j=1}^{D_k}(1-s_{k,j}).
\end{gathered}}
These nonnegative weights sum to one. A compatible parent receives a larger share of the available mass; the unallocated remainder belongs to the current-group expert. The chain feature is \(\mathbf c_k=\sum_{d=0}^{D_k}\omega_{k,d}\mathbf e_{H_{k,d}}\). A singleton chain assigns unit weight to its sole expert.

\textbf{Across-chain aggregation.} We weight alternative chains using the energy of the edge adjacent to the current group. A positive temperature \(\tau\) controls the sensitivity of the weights to energy differences:
\paperdisplay{
\pi_k(M)=\frac{\exp[-E_{e_{k,1}}(M)/\tau]}
{\sum_{j=1}^{K_M}\exp[-E_{e_{j,1}}(M)/\tau]},
\quad \tau>0.
}
This gives greater weight to chains whose immediate parent operations better match the input geometry. For a singleton chain, \(\pi_1=1\). Combining chain weights yields the coefficient of each distinct expert:
\paperdisplay{\begin{gathered}
\alpha_H(M)=\sum_{k=1}^{K_M}\pi_k(M)
\sum_{d:H_{k,d}=H}\omega_{k,d}(M), \\
\sum_{H\in\mathcal A(M)}\alpha_H(M)=1.
\end{gathered}}
We evaluate each distinct expert once and accumulate its contributions across paths through \(\alpha_H\). The resulting normalized coefficients define the expert mixture passed to the task readout \citep{jordan1994experts}. This separates the choice of symmetry resolution within a chain from the weighting of alternative chains.

\begin{table*}[!t]
\centering
\caption{Tensor prediction across crystal-level and atom-resolved tasks. Group rows identify the target. MAE denotes mean absolute error, and FNorm is the mean Frobenius error: dielectric response is dimensionless, elastic stiffness uses an unweighted Voigt matrix in GPa, and Born effective charge scores are atom-weighted in units of \(e\). \(\mathrm{EwT}_{25}\), \(\mathrm{EwT}_{10}\), and \(\mathrm{EwT}_{5}\) report percentages within the corresponding relative-error thresholds. Lower MAE and FNorm and higher EwT are better.}
\label{tab:main-results}
\centering
\small
\setlength{\tabcolsep}{5pt}
\renewcommand{\arraystretch}{1.12}
\begin{tabular}{@{}>{\raggedright\arraybackslash}p{3.8cm}rrrrr@{}}
\toprule
\mbox{\footnotesize Model} & \mbox{\footnotesize MAE \(\downarrow\)} & \mbox{\footnotesize FNorm \(\downarrow\)} & \mbox{\footnotesize \(\mathrm{EwT}_{25}\) (\%) \(\uparrow\)} & \mbox{\footnotesize \(\mathrm{EwT}_{10}\) (\%) \(\uparrow\)} & \mbox{\footnotesize \(\mathrm{EwT}_{5}\) (\%) \(\uparrow\)} \\
\midrule
\multicolumn{6}{@{}l@{}}{\emph{Electronic dielectric tensors}} \\
\addlinespace[2pt]
MEGNet & 0.76 & 4.10 & 72.37 & 34.72 & 12.47 \\
ETGNN & 0.71 & 3.60 & 83.13 & 43.77 & 17.36 \\
GMTNet & 0.62 & 3.32 & 84.84 & 55.26 & 30.07 \\
CEITNet & \underline{0.56} & \underline{3.02} & \underline{86.55} & \underline{57.95} & \underline{32.03} \\
HieraPG (ours) & \textbf{0.47} & \textbf{2.56} & \textbf{89.73} & \textbf{67.97} & \textbf{37.16} \\
\midrule
\multicolumn{6}{@{}l@{}}{\emph{Elastic stiffness tensors}} \\
\addlinespace[2pt]
MEGNet & 6.19 & 77.00 & 55.21 & 13.15 & 5.17 \\
ETGNN & \underline{3.94} & \textbf{43.75} & \textbf{83.14} & \textbf{39.26} & \textbf{17.59} \\
GMTNet & 4.45 & 54.41 & 74.52 & 24.12 & 7.89 \\
CEITNet & 4.03 & 49.18 & 79.78 & \underline{34.72} & 13.51 \\
HieraPG (ours) & \textbf{3.69} & \underline{44.74} & \underline{80.15} & 34.27 & \underline{16.23} \\
\midrule
\multicolumn{6}{@{}l@{}}{\emph{Born effective charges}} \\
\addlinespace[2pt]
ETGNN & \underline{0.18} & 0.89 & \underline{77.15} & \underline{44.65} & \textbf{20.84} \\
GMTNet & \underline{0.18} & \underline{0.88} & 76.84 & 38.30 & 14.63 \\
HieraPG (ours) & \textbf{0.17} & \textbf{0.83} & \textbf{78.25} & \textbf{45.03} & \underline{18.20} \\
\bottomrule
\end{tabular}
\end{table*}

\subsection{Task Readout}\label{task-readout}

We fuse shared and expert features at each atom using routing coefficients shared throughout the crystal:
\paperdisplay{
\mathbf f_i(M)=\mathbf h_i(M)+
\lambda L_{\mathrm{out}}\!\left(
\sum_{H\in\mathcal A(M)}\alpha_H(M)\mathbf e_{i,H}(M)\right).
}
Here \(L_{\mathrm{out}}\) is an equivariant linear map into the shared representation space, and \(\lambda=\operatorname{sigmoid}(\beta)\) with learned scalar \(\beta\). The nonnegative routing coefficients \(\alpha_H\) sum to one, and both \(\alpha_H\) and \(\lambda\) are shared across atoms.

The task-dependent aggregation operator \(\mathcal P_t\) mean-pools the fused node features for crystal-level prediction and retains the ordered node features for atom-resolved prediction. Both settings therefore use the common output map
\paperdisplay{
\widehat{\mathbf y}_t=
\mathcal R_{t,M}\!\left(
\mathcal P_t\!\left((\mathbf f_i(M))_{i=1}^{N}\right)\right).
}
The map \(\mathcal R_{t,M}\) includes the task-specific head and the geometric inputs and tensor constraints associated with \(M\). Since \(L_{\mathrm{out}}\) is linear and the routing and fusion coefficients are shared across atoms, mean pooling commutes with fusion.

We retain GMTNet's response-derivative heads for dielectric and elastic tensors \citep{yan2024gmtnet} and use an atom-resolved equivariant head for full Born effective charge tensors. Task-specific architectures and tensor constraints are detailed in Appendix~\ref{network-architecture-and-hyperparameters}, and batched expert execution in Appendix~\ref{parallel-execution}.

\section{Experiments}\label{experiments}

Our main evaluation covers three tensor prediction tasks: dielectric response, elastic stiffness, and Born effective charges. We examine predictive performance and the roles of point-group feature resolution and hierarchical sharing. The main comparisons report MAE, mean Frobenius error (FNorm), and error-within-threshold (EwT) \citep{yan2024gmtnet}, while focused ablations examine MAE and FNorm on two representative datasets. The phonon density-of-states application is presented in the \hyperref[phonon-density-of-states]{appendix}.

\subsection{Experimental Setup}\label{experimental-setup}

\textbf{Datasets and tasks.} We evaluate crystal-level dielectric response and elastic stiffness, together with atom-resolved Born effective charges (BECs). For dielectric and elastic tasks, we obtain crystal structures and tensor labels from JARVIS-DFT through the released GMTNet collections \citep{choudhary2020jarvis, yan2024gmtnet} and apply physical validity checks, symmetry projection, robust outlier screening, and duplicate-aware splitting. Each structure is paired with the tensor label from the same DFT calculation. The processed datasets contain 4,226 electronic dielectric, 4,549 ionic dielectric, and 10,871 elastic structures. Electronic and ionic dielectric responses are separate targets.
BECs are extracted from JARVIS DFPT calculation files \citep{choudhary2020jarvis, choudhary2020dfpt, baroni2001dfpt} using the repository's atom-resolved pipeline, yielding 4,557 crystals and 66,733 atomic tensors. Each local comparison uses fixed task-specific training, validation, and test partitions. Dataset statistics and preprocessing details are given in Appendix \hyperref[experimental-setups]{Experimental Setups}.

\textbf{Baselines.} We reproduce all baseline methods following their original papers. For crystal-level tensors, the external reference methods are MEGNet, ETGNN, GMTNet, GoeCTP, and CEITNet, according to the tasks reported in the benchmark collection \citep{chen2019megnet, zhong2023etgnn, yan2024gmtnet, hua2026canonicalization, jin2026ceitnet}. For Born effective charges, we reproduce and train both ETGNN and GMTNet on the extracted BEC dataset. Architectural variants of HieraPG are introduced in the ablation studies.

\textbf{Implementation and optimization.} We instantiate the shared equivariant backbone with GMTNet \citep{yan2024gmtnet} and use frozen DPA descriptors for the main tensor models
\citep{li2026dpa4, wang2018deepmd, barrosoluque2024omat, deepmodeling2026dpa4model}. For each property, we initialize and jointly train the downstream backbone, Adapter, experts, routing edge scales, fusion coefficient, and readout using the mean componentwise Huber loss (\(\delta=1\)) \citep{huber1964robust} over the supervised tensor components. We use AdamW \citep{loshchilov2019adamw} with weight decay \(10^{-5}\), batch size 64, and 200 epochs. The learning rate decreases linearly from \(10^{-3}\) to \(10^{-5}\) over optimizer updates. Checkpoint selection minimizes validation component mean absolute error (MAE) at epochs strictly greater than 100. Each run uses one NVIDIA RTX 5090 GPU with 32 GB memory.

\textbf{Evaluation metrics.} MAE averages absolute componentwise errors in the reported target representation. For \(n\) evaluated tensors with errors \(\Delta_b=\widehat{\mathbf y}_b-\mathbf y_b\), the mean Frobenius error is
\paperdisplay{
\mathrm{FNorm}=\frac1n\sum_{b=1}^n\|\Delta_b\|_F.
}
EwT measures the percentage of predictions below a relative-error threshold:
\paperdisplay{
\mathrm{EwT}_{\eta}=\frac{100}{n}\sum_{b=1}^n
\mathbf 1\!\left[
\frac{\|\Delta_b\|_F}{\|\mathbf y_b\|_F+\varepsilon}<\eta
\right],
\quad \eta\in\{0.25,0.10,0.05\},
}
where \(\varepsilon=10^{-5}\) in the benchmark's target units. Dielectric evaluation uses the full \(3\times3\) matrix, and elastic evaluation represents fourth-order stiffness as an unweighted \(6\times6\) Voigt matrix in GPa. Born effective charge scores average over the full atomic \(3\times3\) tensors in units of \(e\). Appendix \hyperref[additional-results]{Additional Results} provides error distributions and ionic dielectric and phDOS predictions.

\subsection{Main Results}\label{main-results}
\begin{figure}[!t]
\centering
\includegraphics[width=\linewidth,keepaspectratio]{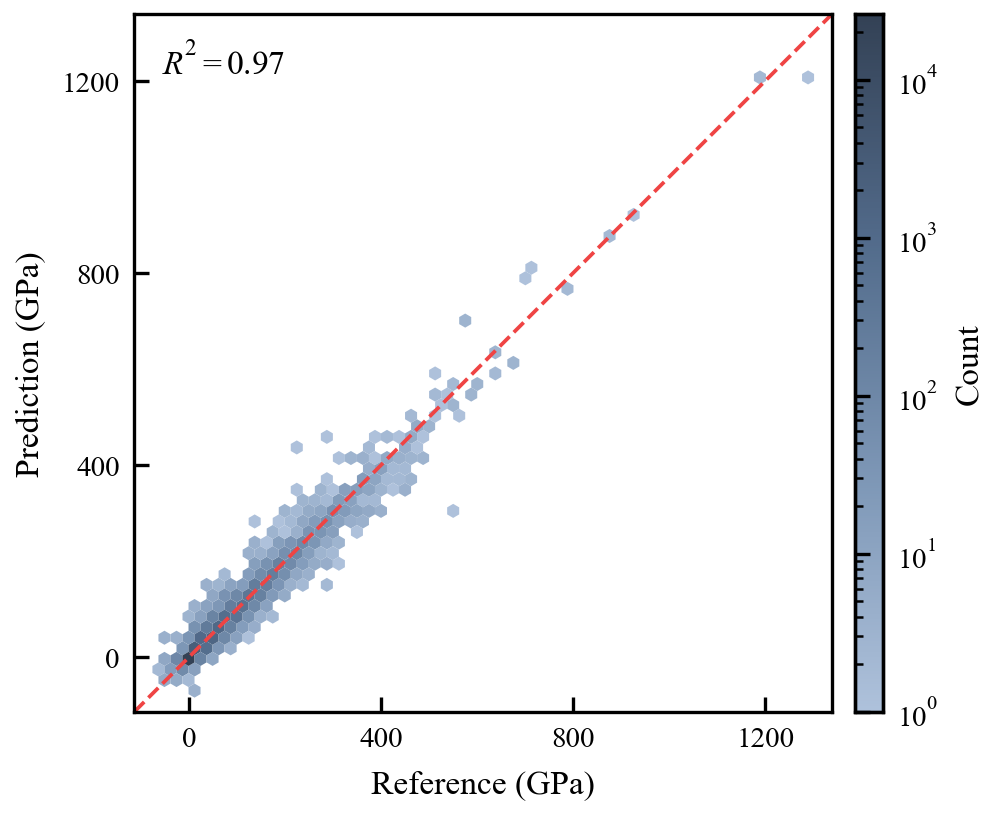}
\caption{Componentwise parity for elastic stiffness. The dashed diagonal
indicates equality between prediction and reference. Hexagonal-bin counts
use a logarithmic color scale, indicated by the Count colorbar.
Stiffness components are shown in GPa.}
\label{fig:source-3}
\end{figure}

Table~\ref{tab:main-results} reports test performance on the three tensor tasks. All reported values are the average of three independent runs. HieraPG obtains the lowest MAE in each case, with reductions of 16.07\%, 6.35\%, and 5.56\% relative to the strongest baselines for electronic dielectric response, elastic stiffness, and Born effective charges, respectively.

For electronic dielectric prediction, HieraPG achieves an MAE of 0.47, compared with 0.56 for CEITNet. It also reduces FNorm from 3.02 to 2.56, a 15.23\% improvement over CEITNet. The largest gain in threshold accuracy occurs at 10\%: \(\mathrm{EwT}_{10}\) reaches 67.97\%, 10.02 percentage points above CEITNet. \(\mathrm{EwT}_{25}\) and \(\mathrm{EwT}_{5}\) also increase by 3.18 and 5.13 percentage points, respectively. Comparisons with baselines using the same frozen DPA descriptors are reported in Appendix~\ref{dpa-input-dielectric-comparison}.

HieraPG's elastic MAE of 3.69 GPa is lower than the 3.94 GPa of ETGNN and 4.03 GPa of CEITNet. Its FNorm of 44.74 GPa is 9.03\% lower than CEITNet and 17.77\% lower than GMTNet. Against GMTNet, \(\mathrm{EwT}_{25}\), \(\mathrm{EwT}_{10}\), and \(\mathrm{EwT}_{5}\) improve by 5.63, 10.15, and 8.34 percentage points; \(\mathrm{EwT}_{25}\) and \(\mathrm{EwT}_{5}\) also exceed CEITNet by 0.37 and 2.72 percentage points. Componentwise elastic predictions are shown in Figure~\ref{fig:source-3}, with \(R^2=0.97\). However, the Fnorm error of HieraPG increased by 2.26\% and EwT values also decrease, relative to ETGNN. This discrepancy is likely because ETGNN benefits from complex three-body interactions that are not fully captured by our GMTNet backbone.

\begin{table}[!b]
\centering
\caption{Ablation studies on electronic dielectric response and elastic stiffness. Row groups isolate point-group feature resolution, hierarchical sharing, geometry-conditioned routing, and shared-expert fusion. Each task reports mean absolute error (MAE) and mean Frobenius error (FNorm); lower values are better. Dielectric errors are dimensionless, and elastic errors are in GPa.}
\label{tab:ablations}
\footnotesize
\setlength{\tabcolsep}{2.5pt}
\renewcommand{\arraystretch}{1.12}
\begin{tabular}{@{}lrrrr@{}}
\toprule
 & \multicolumn{2}{c}{Electronic dielectric} & \multicolumn{2}{c}{Elastic stiffness} \\
\cmidrule(lr){2-3}\cmidrule(lr){4-5}
\mbox{\footnotesize Model} & \mbox{\footnotesize MAE \(\downarrow\)} & \mbox{\footnotesize FNorm \(\downarrow\)} & \mbox{\footnotesize MAE \(\downarrow\)} & \mbox{\footnotesize FNorm \(\downarrow\)} \\
\midrule
\multicolumn{5}{@{}l@{}}{\emph{Point-Group Feature Resolution}} \\
\addlinespace[2pt]
Backbone & 0.52 & 2.85 & 3.81 & 47.19 \\
Dense (active) & 0.51 & 2.76 & 3.84 & 47.35 \\
Dense (stored) & 0.52 & 2.82 & 3.84 & 47.94 \\
\midrule
\multicolumn{5}{@{}l@{}}{\emph{Hierarchical Sharing}} \\
\addlinespace[2pt]
CurrentPG & \underline{0.50} & 2.70 & 3.71 & 45.92 \\
\midrule
\multicolumn{5}{@{}l@{}}{\emph{Geometry-Conditioned Routing}} \\
\addlinespace[2pt]
Learned-\(O(3)\) & 0.51 & 2.77 & 3.87 & 48.19 \\
HieraPG-O3 & 0.51 & 2.78 & 3.81 & 47.26 \\
HieraPG-uniform & 0.51 & 2.77 & \textbf{3.67} & \underline{44.96} \\
\midrule
\multicolumn{5}{@{}l@{}}{\emph{Shared-Expert Fusion}} \\
\addlinespace[2pt]
HieraPG-SF & \textbf{0.47} & \textbf{2.54} & 3.92 & 47.90 \\
\midrule
HieraPG (ours) & \textbf{0.47} & \underline{2.56} & \underline{3.69} & \textbf{44.74} \\
\bottomrule
\end{tabular}
\end{table}

HieraPG predicts Born effective charges with an MAE of 0.17 \(e\), compared with 0.18 \(e\) for both ETGNN and GMTNet. Its FNorm of 0.83 \(e\) is 5.68\% lower than that of GMTNet and 6.74\% lower than that of ETGNN. HieraPG also improves on both baselines at the 25\% and 10\% relative-error thresholds, with \(\mathrm{EwT}_{25}\) of 78.25\% and \(\mathrm{EwT}_{10}\) of 45.03\%. At the 5\% threshold, its \(\mathrm{EwT}_{5}\) of 18.20\% is 3.57 percentage points higher than GMTNet's. Additional parity plots, error distributions, and phonon density-of-states examples are provided in Appendix~\ref{additional-results}.

\subsection{Ablation Studies}\label{ablation-studies}

We evaluate how symmetry-organized expert processing, hierarchical sharing, geometry-conditioned routing, and feature fusion contribute to HieraPG's predictive accuracy. Table~\ref{tab:ablations} reports MAE and FNorm for electronic dielectric and elastic prediction, comparing the complete model with variants that isolate these design choices. Ionic results are reported in Appendix~\ref{extended-ablation-studies}.

We first remove the expert branch (Backbone) to examine its contribution beyond the shared representation. Both MAE and FNorm increase on the two tasks, indicating that shared features benefit from expert processing. Then we use Dense (active) and Dense (stored) to replace the expert bank and router with dense \(O(3)\)-equivariant branches matched to the training-set mean active auxiliary-parameter budget and full stored expert-bank budget, respectively, where the latter excludes routing scales. HieraPG has lower MAE and FNorm under either budget match, supporting the symmetry-based organization of capacity. Subsequently, we investigate restricting execution to the detected group (CurrentPG) isolates ancestor sharing. Access to ancestor experts reduces electronic dielectric and elastic MAE by 6.00\% and 0.54\%, respectively. We also examine how the experts are combined by assigning uniform weights (HieraPG-uniform). Geometry-conditioned weighting lowers electronic MAE by 7.84\% and FNorm on both tasks, suggesting that geometry helps select among symmetry resolutions. Replacing point-group experts with \(O(3)\)-equivariant experts under the same hierarchical router (HieraPG-O3) tests the importance of symmetry-specific transformations, where point-group experts reduce electronic dielectric and elastic FNorm by 7.91\% and 5.33\%, respectively. With the \(O(3)\) bank fixed, we compare hierarchical routing with learned invariant weights (Learned-\(O(3)\)); hierarchical routing gives 1.55\% lower elastic MAE. Finally, we make fusion structure-conditioned (HieraPG-SF). The learned constant coefficient gives 5.87\% lower elastic MAE while matching electronic MAE, supporting the compact fusion used by HieraPG.

\subsection{Expert Utilization}\label{expert-utilization}

\begin{figure}[!t]
\centering
\includegraphics[width=\linewidth,keepaspectratio]{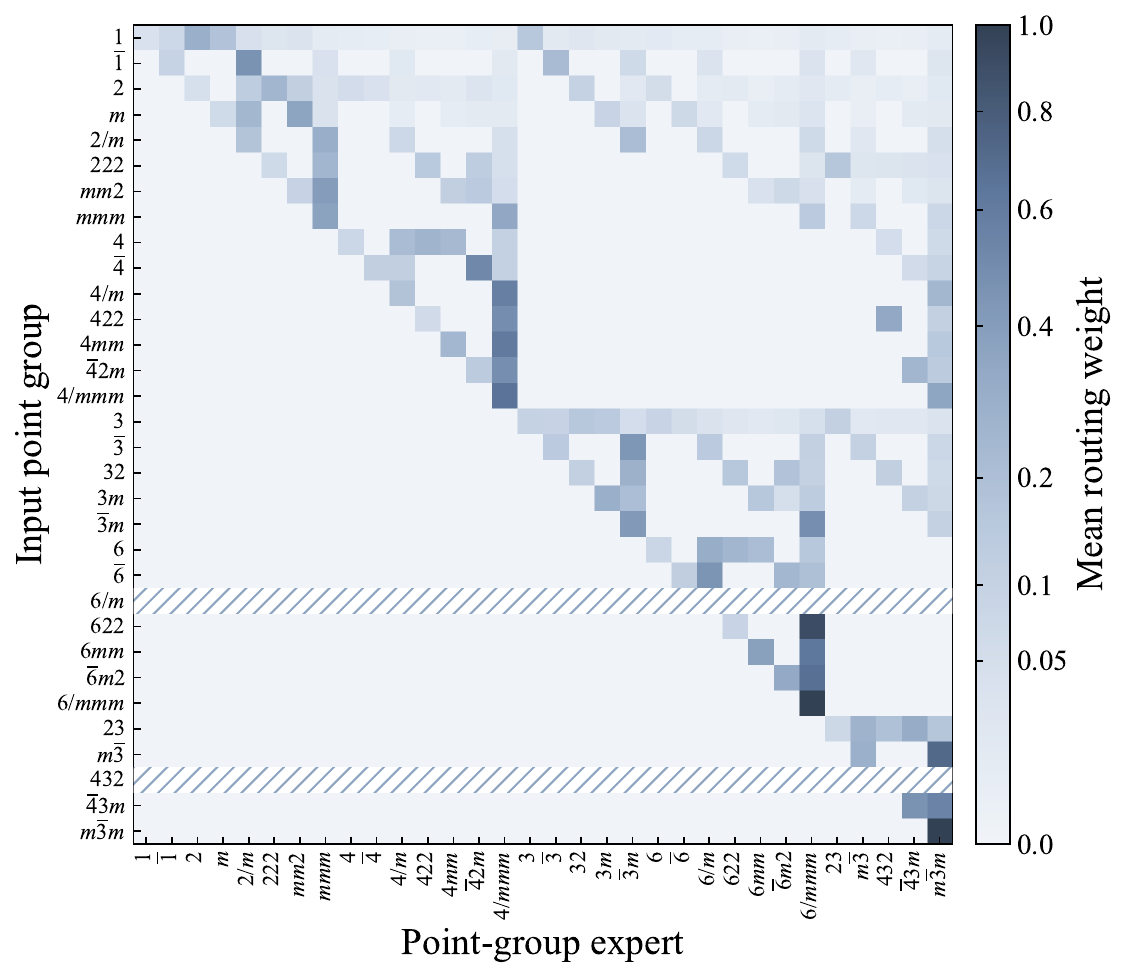}
\caption{Expert utilization for electronic dielectric prediction. Rows denote input point groups; columns denote point-group experts. Colors show mean routing weights across the 4,226-crystal dataset on a square-root color scale. Hatched rows indicate absent input groups.}
\label{fig:expert-utilization}
\end{figure}

We perform an additional analysis of expert weights with the trained electronic dielectric model held fixed. Figure~\ref{fig:expert-utilization} shows how routing distributes weight across the hierarchy. Ancestor experts receive 66.13\% of the total routing weight on average, and their combined weight exceeds 50\% for 3,165 of the 4,226 crystals. The \(6/mmm\) expert is shared by crystals in \(6mm\), \(\overline{6}m2\), and \(\overline{3}m\), with mean weights of 62.37\%, 67.23\%, and 48.08\%, respectively. On the 409-crystal test set, the mean ancestor weight is 64.22\%. These patterns demonstrate that the hierarchy connects distinct crystal classes through shared ancestor transformations. Appendix~\ref{expert-utilization-analysis} details the aggregation and additional statistics.

\section{Conclusion}\label{conclusion}

We propose HieraPG, a hierarchical architecture that makes group--subgroup relations an explicit mechanism for sharing point-group-equivariant transformations across crystals. Experiments on electronic dielectric tensors, elastic stiffness tensors, and Born effective charges demonstrate its effectiveness for both crystal-level and atom-resolved prediction. Controlled ablations support the contributions of point-group specialization, ancestor sharing, and geometry-conditioned aggregation, with capacity-matched comparisons highlighting the value of symmetry-based organization. Future work may explore extending the hierarchy to nonequilibrium structures by incorporating experts associated with top-K closest point groups.

\section*{Impact Statement}

This work advances symmetry-aware machine learning for predicting crystal properties. More accurate predictions of dielectric response, elastic stiffness, and Born effective charges can support materials discovery for electronic, electromechanical, and energy-related applications. By prioritizing candidates for further first-principles calculations, synthesis, and characterization, this approach has the potential to improve the efficiency of materials screening and the use of computational and experimental resources. The study uses publicly available computational materials datasets, supporting transparent evaluation and further research in data-driven materials science.

\section*{AI Disclosure Statement}
We used OpenAI Codex to help duplicated code migration, polish language and check for typos. We also use GPT-6.3 astra for visualization (figure 1 and figure 2). The authors are responsible for all scientific content, including experimental results, claims and attribution.

\bibliography{ref}

\begin{thebibliography}{46}
\providecommand{\natexlab}[1]{#1}
\providecommand{\url}[1]{\texttt{#1}}
\expandafter\ifx\csname urlstyle\endcsname\relax
  \providecommand{\doi}[1]{doi: #1}\else
  \providecommand{\doi}{doi: \begingroup \urlstyle{rm}\Url}\fi

\bibitem[Aroyo(2016)]{aroyo2016tables}
Aroyo, M.~I. (ed.).
\newblock \emph{{International Tables for Crystallography. Volume A:
  Space-Group Symmetry}}.
\newblock International Union of Crystallography, 2 edition, 2016.
\newblock \doi{10.1107/97809553602060000114}.
\newblock URL \url{https://it.iucr.org/A/}.
\newblock Second online edition.

\bibitem[Bachlechner et~al.(2021)Bachlechner, Majumder, Mao, Cottrell, and
  McAuley]{bachlechner2021rezero}
Bachlechner, T., Majumder, B.~P., Mao, H., Cottrell, G., and McAuley, J.
\newblock {{ReZero} is all you need: fast convergence at large depth}.
\newblock In \emph{Proceedings of the Thirty-Seventh Conference on Uncertainty
  in Artificial Intelligence}, volume 161 of \emph{Proceedings of Machine
  Learning Research}, pp.\  1352--1361. PMLR, 2021.
\newblock URL \url{https://proceedings.mlr.press/v161/bachlechner21a.html}.

\bibitem[Baroni et~al.(2001)Baroni, de~Gironcoli, Dal~Corso, and
  Giannozzi]{baroni2001dfpt}
Baroni, S., de~Gironcoli, S., Dal~Corso, A., and Giannozzi, P.
\newblock {Phonons and related crystal properties from density-functional
  perturbation theory}.
\newblock \emph{Reviews of Modern Physics}, 73\penalty0 (2):\penalty0 515--562,
  2001.
\newblock \doi{10.1103/RevModPhys.73.515}.
\newblock URL \url{https://doi.org/10.1103/RevModPhys.73.515}.

\bibitem[Barroso-Luque et~al.(2024)Barroso-Luque, Shuaibi, Fu, Wood, Dzamba,
  Gao, Rizvi, Zitnick, and Ulissi]{barrosoluque2024omat}
Barroso-Luque, L., Shuaibi, M., Fu, X., Wood, B.~M., Dzamba, M., Gao, M.,
  Rizvi, A., Zitnick, C.~L., and Ulissi, Z.~W.
\newblock {Open Materials 2024 ({OMat24}) Inorganic Materials Dataset and
  Models}.
\newblock arXiv preprint, 2024.
\newblock URL \url{https://arxiv.org/abs/2410.12771}.

\bibitem[Batatia et~al.(2022)Batatia, Kov{\'a}cs, Simm, Ortner, and
  Cs{\'a}nyi]{batatia2022mace}
Batatia, I., Kov{\'a}cs, D.~P., Simm, G. N.~C., Ortner, C., and Cs{\'a}nyi, G.
\newblock {{MACE}: Higher Order Equivariant Message Passing Neural Networks for
  Fast and Accurate Force Fields}.
\newblock In \emph{Advances in Neural Information Processing Systems},
  volume~35, pp.\  11423--11436, 2022.
\newblock \doi{10.52202/068431-0830}.
\newblock URL
  \url{https://proceedings.neurips.cc/paper_files/paper/2022/hash/4a36c3c51af11ed9f34615b81edb5bbc-Abstract-Conference.html}.

\bibitem[Butler et~al.(2018)Butler, Davies, Cartwright, Isayev, and
  Walsh]{butler2018machine}
Butler, K.~T., Davies, D.~W., Cartwright, H., Isayev, O., and Walsh, A.
\newblock {Machine learning for molecular and materials science}.
\newblock \emph{Nature}, 559:\penalty0 547--555, 2018.
\newblock \doi{10.1038/s41586-018-0337-2}.
\newblock URL \url{https://doi.org/10.1038/s41586-018-0337-2}.

\bibitem[Chen et~al.(2019)Chen, Ye, Zuo, Zheng, and Ong]{chen2019megnet}
Chen, C., Ye, W., Zuo, Y., Zheng, C., and Ong, S.~P.
\newblock {Graph Networks as a Universal Machine Learning Framework for
  Molecules and Crystals}.
\newblock \emph{Chemistry of Materials}, 31\penalty0 (9):\penalty0 3564--3572,
  2019.
\newblock \doi{10.1021/acs.chemmater.9b01294}.
\newblock URL \url{https://doi.org/10.1021/acs.chemmater.9b01294}.

\bibitem[Chen et~al.(2021)Chen, Andrejevic, Smidt, Ding, Xu, Chi, Nguyen,
  Alatas, Kong, and Li]{chen2021phdos}
Chen, Z., Andrejevic, N., Smidt, T., Ding, Z., Xu, Q., Chi, Y.-T., Nguyen,
  Q.~T., Alatas, A., Kong, J., and Li, M.
\newblock {Direct Prediction of Phonon Density of States With Euclidean Neural
  Networks}.
\newblock \emph{Advanced Science}, 8\penalty0 (12):\penalty0 2004214, 2021.
\newblock \doi{10.1002/advs.202004214}.
\newblock URL \url{https://doi.org/10.1002/advs.202004214}.

\bibitem[Choudhary(2020)]{choudhary2020jarvisraw}
Choudhary, K.
\newblock {{JARVIS-DFT-Raw-files}}.
\newblock Figshare, 2020.
\newblock URL \url{https://doi.org/10.6084/m9.figshare.13154159.v1}.
\newblock Version 1, released October 28, 2020. Index file:
  \texttt{figshare\_data-10-28-2020.json.zip}, file ID 25295732.

\bibitem[Choudhary et~al.(2020{\natexlab{a}})Choudhary, Garrity, Reid, DeCost,
  Biacchi, Hight~Walker, Trautt, Hattrick-Simpers, Kusne, Centrone, Davydov,
  Jiang, Pachter, Cheon, Reed, Agrawal, Qian, Sharma, Zhuang, Kalinin, Sumpter,
  Pilania, Acar, Mandal, Haule, Vanderbilt, Rabe, and
  Tavazza]{choudhary2020jarvis}
Choudhary, K., Garrity, K.~F., Reid, A. C.~E., DeCost, B., Biacchi, A.~J.,
  Hight~Walker, A.~R., Trautt, Z., Hattrick-Simpers, J., Kusne, A.~G.,
  Centrone, A., Davydov, A., Jiang, J., Pachter, R., Cheon, G., Reed, E.,
  Agrawal, A., Qian, X., Sharma, V., Zhuang, H., Kalinin, S.~V., Sumpter,
  B.~G., Pilania, G., Acar, P., Mandal, S., Haule, K., Vanderbilt, D., Rabe,
  K., and Tavazza, F.
\newblock {The joint automated repository for various integrated simulations
  ({JARVIS}) for data-driven materials design}.
\newblock \emph{npj Computational Materials}, 6:\penalty0 173,
  2020{\natexlab{a}}.
\newblock \doi{10.1038/s41524-020-00440-1}.
\newblock URL \url{https://doi.org/10.1038/s41524-020-00440-1}.

\bibitem[Choudhary et~al.(2020{\natexlab{b}})Choudhary, Garrity, Sharma,
  Biacchi, Hight~Walker, and Tavazza]{choudhary2020dfpt}
Choudhary, K., Garrity, K.~F., Sharma, V., Biacchi, A.~J., Hight~Walker, A.~R.,
  and Tavazza, F.
\newblock {High-throughput density functional perturbation theory and machine
  learning predictions of infrared, piezoelectric, and dielectric responses}.
\newblock \emph{npj Computational Materials}, 6\penalty0 (1):\penalty0 64,
  2020{\natexlab{b}}.
\newblock \doi{10.1038/s41524-020-0337-2}.
\newblock URL \url{https://doi.org/10.1038/s41524-020-0337-2}.

\bibitem[{DeepModeling Community}(2026)]{deepmodeling2026dpa4model}
{DeepModeling Community}.
\newblock {{DPA4-OMat24}: {DPA4-Plus-OMat24-v20260805}}.
\newblock Hugging Face model repository, 2026.
\newblock URL \url{https://huggingface.co/deepmodelingcommunity/DPA4-OMat24}.
\newblock Model checkpoint DPA4-Plus-OMat24-v20260805.pt; repository revision
  173bfd5a26f90a756ee891777270ef117078d9be.

\bibitem[Du et~al.(2022)Du, Zhang, Du, Meng, Chen, Zheng, Shao, and
  Liu]{du2022frames}
Du, W., Zhang, H., Du, Y., Meng, Q., Chen, W., Zheng, N., Shao, B., and Liu,
  T.-Y.
\newblock {{SE(3)} Equivariant Graph Neural Networks with Complete Local
  Frames}.
\newblock In \emph{Proceedings of the 39th International Conference on Machine
  Learning}, volume 162 of \emph{Proceedings of Machine Learning Research},
  pp.\  5583--5608. PMLR, 2022.
\newblock URL \url{https://proceedings.mlr.press/v162/du22e.html}.

\bibitem[Elfwing et~al.(2018)Elfwing, Uchibe, and Doya]{elfwing2018silu}
Elfwing, S., Uchibe, E., and Doya, K.
\newblock {Sigmoid-weighted linear units for neural network function
  approximation in reinforcement learning}.
\newblock \emph{Neural Networks}, 107:\penalty0 3--11, 2018.
\newblock \doi{10.1016/j.neunet.2017.12.012}.
\newblock URL \url{https://doi.org/10.1016/j.neunet.2017.12.012}.

\bibitem[Geiger \& Smidt(2022)Geiger and Smidt]{geiger2022e3nn}
Geiger, M. and Smidt, T.
\newblock {{e3nn}: Euclidean Neural Networks}.
\newblock arXiv preprint, 2022.
\newblock URL \url{https://arxiv.org/abs/2207.09453}.

\bibitem[Glorot \& Bengio(2010)Glorot and Bengio]{glorot2010initialization}
Glorot, X. and Bengio, Y.
\newblock {Understanding the difficulty of training deep feedforward neural
  networks}.
\newblock In \emph{Proceedings of the Thirteenth International Conference on
  Artificial Intelligence and Statistics}, volume~9 of \emph{Proceedings of
  Machine Learning Research}, pp.\  249--256. PMLR, 2010.
\newblock URL \url{https://proceedings.mlr.press/v9/glorot10a.html}.

\bibitem[Gregoire et~al.(2022)Gregoire, Kong, Ricci, Guevarra, Neaton, and
  Gomes]{gregoire2022dosdata}
Gregoire, J.~M., Kong, S., Ricci, F., Guevarra, D., Neaton, J.~B., and Gomes,
  C.~P.
\newblock {Density of States Prediction for Materials Discovery via Contrastive
  Learning from Probabilistic Embeddings}.
\newblock CaltechDATA, 2022.
\newblock URL \url{https://data.caltech.edu/records/y7nkc-g8k29}.
\newblock Data set, version 1.0.

\bibitem[Grisafi et~al.(2018)Grisafi, Wilkins, Cs{\'a}nyi, and
  Ceriotti]{grisafi2018symmetry}
Grisafi, A., Wilkins, D.~M., Cs{\'a}nyi, G., and Ceriotti, M.
\newblock {Symmetry-Adapted Machine Learning for Tensorial Properties of
  Atomistic Systems}.
\newblock \emph{Physical Review Letters}, 120:\penalty0 036002, 2018.
\newblock \doi{10.1103/PhysRevLett.120.036002}.
\newblock URL \url{https://doi.org/10.1103/PhysRevLett.120.036002}.

\bibitem[Heilman \& Yan(2026)Heilman and Yan]{heilman2026pointgroup}
Heilman, A.~J. and Yan, Q.
\newblock {Point Group Equivariant Graph Neural Networks for Materials}.
\newblock arXiv preprint, 2026.
\newblock URL \url{https://arxiv.org/abs/2607.16871}.

\bibitem[Higham(1986)]{higham1986polar}
Higham, N.~J.
\newblock {Computing the Polar Decomposition---with Applications}.
\newblock \emph{SIAM Journal on Scientific and Statistical Computing},
  7\penalty0 (4):\penalty0 1160--1174, 1986.
\newblock \doi{10.1137/0907079}.
\newblock URL \url{https://doi.org/10.1137/0907079}.

\bibitem[Hohenberg \& Kohn(1964)Hohenberg and Kohn]{hohenberg1964density}
Hohenberg, P. and Kohn, W.
\newblock {Inhomogeneous Electron Gas}.
\newblock \emph{Physical Review}, 136\penalty0 (3B):\penalty0 B864--B871, 1964.
\newblock \doi{10.1103/PhysRev.136.B864}.
\newblock URL \url{https://doi.org/10.1103/PhysRev.136.B864}.

\bibitem[Horn \& Johnson(2013)Horn and Johnson]{horn2013matrix}
Horn, R.~A. and Johnson, C.~R.
\newblock \emph{{Matrix Analysis}}.
\newblock Cambridge University Press, 2 edition, 2013.
\newblock \doi{10.1017/CBO9781139020411}.
\newblock URL \url{https://doi.org/10.1017/CBO9781139020411}.

\bibitem[Hua et~al.(2026)Hua, Yang, Lin, and Zhou]{hua2026canonicalization}
Hua, H., Yang, J., Lin, W., and Zhou, P.
\newblock {Revisiting the Canonicalization for Fast and Accurate Crystal Tensor
  Property Prediction}.
\newblock \emph{Proceedings of the AAAI Conference on Artificial Intelligence},
  40\penalty0 (1):\penalty0 417--425, 2026.
\newblock \doi{10.1609/aaai.v40i1.37004}.
\newblock URL \url{https://doi.org/10.1609/aaai.v40i1.37004}.

\bibitem[Huber(1964)]{huber1964robust}
Huber, P.~J.
\newblock {Robust Estimation of a Location Parameter}.
\newblock \emph{The Annals of Mathematical Statistics}, 35\penalty0
  (1):\penalty0 73--101, 1964.
\newblock \doi{10.1214/aoms/1177703732}.
\newblock URL \url{https://doi.org/10.1214/aoms/1177703732}.

\bibitem[Iglewicz \& Hoaglin(1993)Iglewicz and Hoaglin]{iglewicz1993outliers}
Iglewicz, B. and Hoaglin, D.~C.
\newblock \emph{{How to Detect and Handle Outliers}}, volume~16 of \emph{ASQC
  Basic References in Quality Control}.
\newblock ASQC Quality Press, Milwaukee, WI, 1993.
\newblock ISBN 9780873892476.
\newblock URL
  \url{https://api.pageplace.de/preview/DT0400.9780873892605_A45878392/preview-9780873892605_A45878392.pdf}.

\bibitem[Jin et~al.(2026)Jin, Yuan, and Tao]{jin2026ceitnet}
Jin, D., Yuan, Y., and Tao, X.
\newblock {Efficient Equivariant High-Order Crystal Tensor Prediction via
  {Cartesian} Local-Environment Many-Body Coupling}.
\newblock arXiv preprint, 2026.
\newblock URL \url{https://arxiv.org/abs/2602.04323}.

\bibitem[Jordan \& Jacobs(1994)Jordan and Jacobs]{jordan1994experts}
Jordan, M.~I. and Jacobs, R.~A.
\newblock {Hierarchical Mixtures of Experts and the {EM} Algorithm}.
\newblock \emph{Neural Computation}, 6\penalty0 (2):\penalty0 181--214, 1994.
\newblock \doi{10.1162/neco.1994.6.2.181}.
\newblock URL \url{https://doi.org/10.1162/neco.1994.6.2.181}.

\bibitem[Kohn \& Sham(1965)Kohn and Sham]{kohn1965selfconsistent}
Kohn, W. and Sham, L.~J.
\newblock {Self-Consistent Equations Including Exchange and Correlation
  Effects}.
\newblock \emph{Physical Review}, 140\penalty0 (4A):\penalty0 A1133--A1138,
  1965.
\newblock \doi{10.1103/PhysRev.140.A1133}.
\newblock URL \url{https://doi.org/10.1103/PhysRev.140.A1133}.

\bibitem[Kong et~al.(2022)Kong, Ricci, Guevarra, Neaton, Gomes, and
  Gregoire]{kong2022mat2spec}
Kong, S., Ricci, F., Guevarra, D., Neaton, J.~B., Gomes, C.~P., and Gregoire,
  J.~M.
\newblock {Density of states prediction for materials discovery via contrastive
  learning from probabilistic embeddings}.
\newblock \emph{Nature Communications}, 13:\penalty0 949, 2022.
\newblock \doi{10.1038/s41467-022-28543-x}.
\newblock URL \url{https://doi.org/10.1038/s41467-022-28543-x}.

\bibitem[Kuhn(1955)]{kuhn1955assignment}
Kuhn, H.~W.
\newblock {The {Hungarian} method for the assignment problem}.
\newblock \emph{Naval Research Logistics Quarterly}, 2\penalty0
  (1--2):\penalty0 83--97, 1955.
\newblock \doi{10.1002/nav.3800020109}.
\newblock URL \url{https://doi.org/10.1002/nav.3800020109}.

\bibitem[Kutana et~al.(2025)Kutana, Shimizu, Watanabe, and
  Asahi]{kutana2025born}
Kutana, A., Shimizu, K., Watanabe, S., and Asahi, R.
\newblock {Representing {Born} effective charges with equivariant graph
  convolutional neural networks}.
\newblock \emph{Scientific Reports}, 15:\penalty0 16719, 2025.
\newblock \doi{10.1038/s41598-025-01250-5}.
\newblock URL \url{https://doi.org/10.1038/s41598-025-01250-5}.

\bibitem[Li et~al.(2026)Li, Li, Peng, Xue, Zhang, Zhang, and Wang]{li2026dpa4}
Li, T., Li, W., Peng, A., Xue, J., Zhang, L., Zhang, D., and Wang, H.
\newblock {{DPA4}: Pushing the Accuracy-Cost Frontier of Interatomic Potentials
  with {EMFA SO(2)} Convolution}.
\newblock arXiv preprint, 2026.
\newblock URL \url{https://arxiv.org/abs/2606.02419}.

\bibitem[Loshchilov \& Hutter(2019)Loshchilov and Hutter]{loshchilov2019adamw}
Loshchilov, I. and Hutter, F.
\newblock {Decoupled Weight Decay Regularization}.
\newblock In \emph{International Conference on Learning Representations}, 2019.
\newblock URL \url{https://openreview.net/forum?id=Bkg6RiCqY7}.

\bibitem[Louis et~al.(2020)Louis, Zhao, Nasiri, Wang, Song, Liu, and
  Hu]{louis2020gatgnn}
Louis, S.-Y., Zhao, Y., Nasiri, A., Wang, X., Song, Y., Liu, F., and Hu, J.
\newblock {Graph convolutional neural networks with global attention for
  improved materials property prediction}.
\newblock \emph{Physical Chemistry Chemical Physics}, 22:\penalty0
  18141--18148, 2020.
\newblock \doi{10.1039/D0CP01474E}.
\newblock URL \url{https://doi.org/10.1039/D0CP01474E}.

\bibitem[Merchant et~al.(2023)Merchant, Batzner, Schoenholz, Aykol, Cheon, and
  Cubuk]{merchant2023scaling}
Merchant, A., Batzner, S., Schoenholz, S.~S., Aykol, M., Cheon, G., and Cubuk,
  E.~D.
\newblock Scaling deep learning for materials discovery.
\newblock \emph{Nature}, 624:\penalty0 80--85, 2023.
\newblock \doi{10.1038/s41586-023-06735-9}.
\newblock URL \url{https://www.nature.com/articles/s41586-023-06735-9}.

\bibitem[Nye(1985)]{nye1985crystals}
Nye, J.~F.
\newblock \emph{{Physical Properties of Crystals: Their Representation by
  Tensors and Matrices}}.
\newblock Clarendon Press, Oxford, 1985.
\newblock ISBN 9780198511656.
\newblock URL
  \url{https://research-information.bris.ac.uk/en/publications/physical-properties-of-crystals/}.

\bibitem[Sch{\"u}tt et~al.(2021)Sch{\"u}tt, Unke, and
  Gastegger]{schutt2021painn}
Sch{\"u}tt, K., Unke, O., and Gastegger, M.
\newblock {Equivariant message passing for the prediction of tensorial
  properties and molecular spectra}.
\newblock In \emph{Proceedings of the 38th International Conference on Machine
  Learning}, volume 139 of \emph{Proceedings of Machine Learning Research},
  pp.\  9377--9388. PMLR, 2021.
\newblock URL \url{https://proceedings.mlr.press/v139/schutt21a.html}.

\bibitem[Serre(1977)]{serre1977representations}
Serre, J.-P.
\newblock \emph{{Linear Representations of Finite Groups}}, volume~42 of
  \emph{Graduate Texts in Mathematics}.
\newblock Springer, New York, 1977.
\newblock \doi{10.1007/978-1-4684-9458-7}.
\newblock URL \url{https://doi.org/10.1007/978-1-4684-9458-7}.

\bibitem[Thomas et~al.(2018)Thomas, Smidt, Kearnes, Yang, Li, Kohlhoff, and
  Riley]{thomas2018tensor}
Thomas, N., Smidt, T., Kearnes, S., Yang, L., Li, L., Kohlhoff, K., and Riley,
  P.
\newblock {Tensor field networks: Rotation- and translation-equivariant neural
  networks for {3D} point clouds}.
\newblock arXiv preprint, 2018.
\newblock URL \url{https://arxiv.org/abs/1802.08219}.

\bibitem[Togo et~al.(2024)Togo, Shinohara, and Tanaka]{togo2024spglib}
Togo, A., Shinohara, K., and Tanaka, I.
\newblock {Spglib: a software library for crystal symmetry search}.
\newblock \emph{Science and Technology of Advanced Materials: Methods},
  4\penalty0 (1):\penalty0 2384822, 2024.
\newblock \doi{10.1080/27660400.2024.2384822}.
\newblock URL \url{https://doi.org/10.1080/27660400.2024.2384822}.

\bibitem[Villani(2009)]{villani2009transport}
Villani, C.
\newblock \emph{{Optimal Transport: Old and New}}, volume 338 of
  \emph{Grundlehren der mathematischen Wissenschaften}.
\newblock Springer, Berlin, Heidelberg, 2009.
\newblock \doi{10.1007/978-3-540-71050-9}.
\newblock URL \url{https://doi.org/10.1007/978-3-540-71050-9}.

\bibitem[Wang et~al.(2018)Wang, Zhang, Han, and E]{wang2018deepmd}
Wang, H., Zhang, L., Han, J., and E, W.
\newblock {{DeePMD-kit}: A deep learning package for many-body potential energy
  representation and molecular dynamics}.
\newblock \emph{Computer Physics Communications}, 228:\penalty0 178--184, 2018.
\newblock \doi{10.1016/j.cpc.2018.03.016}.
\newblock URL \url{https://doi.org/10.1016/j.cpc.2018.03.016}.

\bibitem[Wen et~al.(2024)Wen, Horton, Munro, Huck, and Persson]{wen2024matten}
Wen, M., Horton, M.~K., Munro, J.~M., Huck, P., and Persson, K.~A.
\newblock {An equivariant graph neural network for the elasticity tensors of
  all seven crystal systems}.
\newblock \emph{Digital Discovery}, 3:\penalty0 869--882, 2024.
\newblock \doi{10.1039/D3DD00233K}.
\newblock URL \url{https://doi.org/10.1039/D3DD00233K}.

\bibitem[Xie \& Grossman(2018)Xie and Grossman]{xie2018cgcnn}
Xie, T. and Grossman, J.~C.
\newblock {Crystal Graph Convolutional Neural Networks for an Accurate and
  Interpretable Prediction of Material Properties}.
\newblock \emph{Physical Review Letters}, 120:\penalty0 145301, 2018.
\newblock \doi{10.1103/PhysRevLett.120.145301}.
\newblock URL \url{https://doi.org/10.1103/PhysRevLett.120.145301}.

\bibitem[Yan et~al.(2024)Yan, Saxton, Qian, Qian, and Ji]{yan2024gmtnet}
Yan, K., Saxton, A., Qian, X., Qian, X., and Ji, S.
\newblock {A Space Group Symmetry Informed Network for {O(3)} Equivariant
  Crystal Tensor Prediction}.
\newblock In \emph{Proceedings of the 41st International Conference on Machine
  Learning}, volume 235 of \emph{Proceedings of Machine Learning Research},
  pp.\  55797--55813. PMLR, 2024.
\newblock URL \url{https://proceedings.mlr.press/v235/yan24d.html}.

\bibitem[Zhong et~al.(2023)Zhong, Yu, Gong, and Xiang]{zhong2023etgnn}
Zhong, Y., Yu, H., Gong, X., and Xiang, H.
\newblock {A General Tensor Prediction Framework Based on Graph Neural
  Networks}.
\newblock \emph{The Journal of Physical Chemistry Letters}, 14\penalty0
  (28):\penalty0 6339--6348, 2023.
\newblock \doi{10.1021/acs.jpclett.3c01200}.
\newblock URL \url{https://doi.org/10.1021/acs.jpclett.3c01200}.

\end{thebibliography}
\bibliographystyle{icml2026}
\clearpage
\appendix
\onecolumn
\section*{Appendix}
\label{appendix}

\section{Preliminaries}\label{preliminaries}

\subsection{Periodic Crystals and Prediction Tasks}\label{periodic-crystals-and-prediction-tasks}

We represent a crystal cell containing \(N\) atoms by \(M=(A,P,L)\). Here \(A=(a_1,\ldots,a_N)\) lists the atomic numbers, \(P=[\mathbf p_1,\ldots,\mathbf p_N]\in\mathbb R^{3\times N}\) contains Cartesian positions, and \(L=[\mathbf l_1,\mathbf l_2,\mathbf l_3]\in\mathbb R^{3\times3}\) is a nonsingular lattice matrix with lattice vectors as columns. The cell generates the infinite periodic structure
\paperdisplay{
\widetilde M=
\left\{(a_i,\mathbf p_i+L\mathbf n):
i\in\{1,\ldots,N\},\ \mathbf n\in\mathbb Z^3\right\}.
}

We encode local environments as a directed periodic graph \(\mathcal G_M=(V_M,E_M)\), with \(V_M=\{1,\ldots,N\}\). An edge \((i,j,\mathbf n)\) connects atom \(i\) to a periodic image of atom \(j\). For a cutoff radius \(r_c>0\), its displacement and inclusion rule are
\paperdisplay{\begin{gathered}
\mathbf d_{ij}^{(\mathbf n)}=\mathbf p_j+L\mathbf n-\mathbf p_i, \\
E_M=\left\{(i,j,\mathbf n):
0<\|\mathbf d_{ij}^{(\mathbf n)}\|_2<r_c\right\}.
\end{gathered}}
Retaining the image index distinguishes edges connecting the same pair of cell atoms through different periodic copies. Relative displacements remove a common translation while preserving directional information \citep{xie2018cgcnn, yan2024gmtnet}. For an individual edge, we also write its image offset as \(\mathbf n_{ij}\) and its displacement as \(\mathbf d_{ij}\).

For task \(t\), let \(\mathcal Y_t\) denote the space of an individual response \(\mathbf y\). A predictor \(F_t\) returns a crystal-level response in \(\mathcal Y_t\) or an atom-resolved collection in \(\mathcal Y_t^N\). Crystal-level predictions are invariant to atom reordering, whereas atom-resolved predictions follow the same reordering. Scalar targets and phonon density of states use invariant output channels.

\subsection{Crystal Symmetry and Tensor Covariance}\label{crystal-symmetry-and-tensor-covariance}

The Euclidean group \(E(3)\) consists of rotations, reflections, and translations. For \(g=(Q,\mathbf t)\) with \(Q\in O(3)\) and \(\mathbf t\in\mathbb R^3\), its action on the cell is
\paperdisplay{
g\cdot M=
\left(A,QP+\mathbf t\mathbf 1_N^{\mathsf T},QL\right),
}
where \(\mathbf 1_N\) is the length-\(N\) vector of ones. Let \(\rho_t(Q)\) denote the action of \(Q\) on \(\mathcal Y_t\), applied sitewise for atom-resolved outputs. A predictor of a translation-invariant response is equivariant when
\paperdisplay{
F_t(g\cdot M)=\rho_t(Q)F_t(M).
}
For a second-order Cartesian tensor \(T\), this action is \(\rho_t(Q)T=QTQ^{\mathsf T}\). For scalar channels, \(\rho_t(Q)\) is the identity. Atom-resolved outputs obey the same tensor transformation law at their corresponding sites \citep{nye1985crystals, geiger2022e3nn}.

The space group \(SG_M\) is the stabilizer of the infinite decorated structure \(\widetilde M\). Mapping each space-group operation to its linear part gives the point group \(G_M\):
\paperdisplay{
\begin{aligned}
SG_M&=\{(Q,\mathbf t)\in E(3):
(Q,\mathbf t)\widetilde M=\widetilde M\},\\
G_M&=\{Q:\exists\,\mathbf t,\ (Q,\mathbf t)\in SG_M\}
\cong SG_M/\mathcal T_M,
\end{aligned}
}
where \(\mathcal T_M\) is the lattice-translation subgroup, the kernel of this map. The finite group \(G_M\) specifies the symmetry constraints on a homogeneous crystal-level response. Neumann's principle requires
\paperdisplay{
\rho_t(Q)\mathbf y=\mathbf y,\quad Q\in G_M.
}

For atom-resolved responses, symmetry acts jointly on tensor components and atomic-site labels. If \(g=(Q,\mathbf t)\) maps site \(i\) to a symmetry-related site \(j\) up to a periodic image, their responses satisfy \(\mathbf y_j=\rho_t(Q)\mathbf y_i\). These relations describe the symmetry of a fixed crystal, together with the coordinate covariance defined above. \citep{aroyo2016tables, nye1985crystals}

\section{Point-Group Distributions}\label{point-group-distributions}

\begin{figure}[!htb]
\centering
\includegraphics[width=\linewidth,height=0.70\textheight,keepaspectratio]{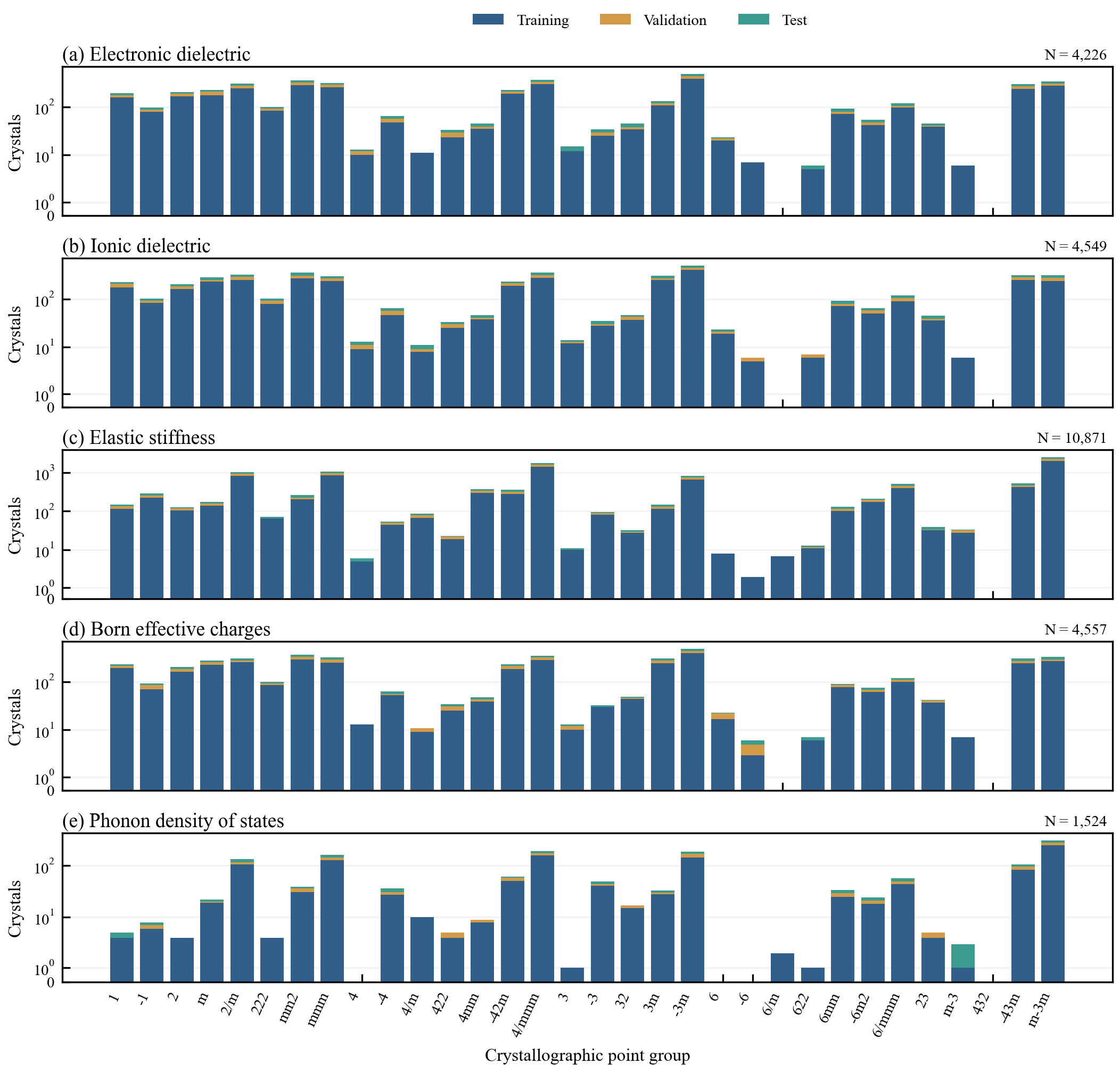}
\caption{Point-group frequencies across the five datasets. Stacked bars separate
training, validation, and test structures; the vertical axis uses a
symmetric logarithmic scale to include zero counts. Dielectric and
elastic data are obtained from JARVIS-DFT and processed as described in
Experimental Setups.}
\label{fig:source-4}
\end{figure}

We determine crystallographic point groups with spglib \citep{togo2024spglib} at a positional tolerance of \(10^{-5}\) Å. The processed electronic and ionic dielectric datasets each cover 30 point groups, and the elastic dataset covers 31.
The BEC and fixed phDOS datasets cover 30 and 28 groups, respectively. These counts refer to distinct point groups across all assigned structures. Dataset size and symmetry coverage are summarized in Table~\ref{tab:dataset-statistics}. Table~\ref{tab:point-group-coverage} reports point-group coverage for the training, validation, and test partitions of each dataset. Figure~\ref{fig:source-4} shows the corresponding point-group frequencies for the training, validation, and test splits.

\begin{table}[htbp]
\centering
\caption{Point-group coverage of the processed datasets. Entries count distinct crystallographic point groups in the entire dataset and in each training, validation, and test partition. phDOS denotes the phonon density-of-states dataset.}
\label{tab:point-group-coverage}
\centering
\small
\setlength{\tabcolsep}{4pt}
\renewcommand{\arraystretch}{1.12}
\begin{tabularx}{\linewidth}{@{}>{\raggedright\arraybackslash}Xrrrr@{}}
\toprule
\mbox{\footnotesize Dataset} & \mbox{\footnotesize All point groups} & \mbox{\footnotesize Training point groups} & \mbox{\footnotesize Validation point groups} & \mbox{\footnotesize Test point groups} \\
\midrule
Electronic dielectric & 30 & 30 & 25 & 27 \\
Ionic dielectric & 30 & 30 & 29 & 27 \\
Elastic stiffness & 31 & 31 & 25 & 28 \\
Born effective charges & 30 & 30 & 26 & 27 \\
phDOS & 28 & 28 & 20 & 18 \\
\bottomrule
\end{tabularx}
\end{table}

\section{Experimental Setups}\label{experimental-setups}

\textbf{Dielectric and elastic tensors.} We obtain electronic and ionic dielectric tensors and elastic stiffness tensors, together with their crystal structures, from JARVIS-DFT through the released GMTNet collections \citep{choudhary2020jarvis, yan2024gmtnet}. Structures and tensor labels are paired within the same DFT calculation and retain their Cartesian frame. We check structural validity, intrinsic tensor symmetry, point-group consistency, and physical stability, and project accepted tensors onto their intrinsic and crystallographic symmetry subspaces. Crystal symmetry is determined with spglib \citep{togo2024spglib} at a tolerance of \(10^{-5}\) Å. Robust statistical outliers are removed using a modified-\(z\) \citep{iglewicz1993outliers} threshold of 8; agreeing duplicates are collapsed using primitive-cell fingerprints, and unresolved label conflicts are excluded. Duplicate groups are assigned deterministically to approximately 8:1:1 training, validation, and test partitions, with memberships preserved during subsequent filtering. Electronic and ionic targets are screened separately using \(\max_{ij}|\varepsilon_{ij}|<100\). Elastic labels are converted from kbar to GPa by division by 10 and screened using \(\max_{IJ}|C_{IJ}|<1{,}500\) GPa. Relative dielectric tensors are dimensionless, and stiffness uses the Voigt ordering \((xx,yy,zz,xy,yz,xz)\). The resulting split sizes are reported below.

\textbf{Born effective charge construction.} We use the DFPT raw-file release associated with \citet{choudhary2020dfpt}\footnote{\url{https://figshare.com/projects/JARVIS-DFT_DFPT_raw_input_output_files/82118}.}, accessed through the frozen October 28, 2020 JARVIS raw-file index, version 1 \citep{choudhary2020jarvisraw}. The original study reports 5,015 materials, whereas this index lists 5,000 DFPT archives. The repository extracts the final Born-charge block and its matching geometry from each JARVIS DFPT archive \citep{choudhary2020jarvis, baroni2001dfpt}, verifying the supplied archive checksum and atom ordering. Of 5,000 indexed archives, 4,998 yield valid records and two contain invalid upstream XML. Geometry, finite-value, and joint site/tensor symmetry checks precede selection: the cell volume must exceed \(10^{-6}\) Å\(^3\), and the maximum relative residual under a simultaneous spatial transformation and atom permutation must be at most \(5\times10^{-3}\). A primitive-structure fingerprint assigns duplicate groups deterministically to training, validation, or test using 8:1:1 hash intervals. Agreeing duplicates are collapsed only when their site ordering and coordinate frame match; conflicting labels are excluded. Outlier thresholds are fitted on the training structures using the log-transformed mean atomic tensor norm and largest absolute component, with an absolute modified-\(z\) \citep{iglewicz1993outliers} threshold of 8. The final dataset contains 4,557 structures and 66,733 atoms. Labels retain all nine components in the original atom order, including antisymmetric components. Neither acoustic-sum-rule projection nor a crystal-level point-group mask is applied to atomic labels.

\textbf{Structure and target statistics.} Table~\ref{tab:tensor-datasets} summarizes the sources, processed dataset sizes, split counts, target representations, and units of the tensor benchmarks.

\begin{table}[htbp]
\centering
\caption{Tensor benchmarks, targets, and fixed data partitions. Train, Val, and Test denote training, validation, and test crystal counts. Born effective charge targets additionally retain the atom dimension. Relative dielectric response is dimensionless, elastic stiffness is reported in GPa, and atomic charge tensors use units of \(e\).}
\label{tab:tensor-datasets}
\centering
\small
\setlength{\tabcolsep}{4pt}
\renewcommand{\arraystretch}{1.12}
\begin{tabularx}{\linewidth}{@{}>{\raggedright\arraybackslash}X>{\raggedright\arraybackslash}Xr>{\raggedright\arraybackslash}X>{\raggedright\arraybackslash}X>{\raggedright\arraybackslash}X@{}}
\toprule
\mbox{\footnotesize Task} & \mbox{\footnotesize Data source} & \mbox{\footnotesize Crystals} & \mbox{\footnotesize Train / Val / Test} & \mbox{\footnotesize Target per crystal} & \mbox{\footnotesize Unit} \\
\midrule
Electronic dielectric & JARVIS-DFT & 4,226 & 3,395 / 422 / 409 & \(3\times3\)tensor & Dimensionless \\
Ionic dielectric & JARVIS-DFT & 4,549 & 3,585 / 487 / 477 & \(3\times3\) tensor & Dimensionless \\
Elastic stiffness & JARVIS-DFT & 10,871 & 8,720 / 1,048 / 1,103 & \(6\times6\) tensor & GPa \\
Born effective charges & JARVIS DFPT extraction & 4,557 & 3,689 / 448 / 420 & \(n_{\mathrm{atom}}\times3\times3\) tensor & \(e\) \\
\bottomrule
\end{tabularx}
\end{table}

\begin{figure}[!htb]
\centering
\includegraphics[width=\linewidth,height=0.70\textheight,keepaspectratio]{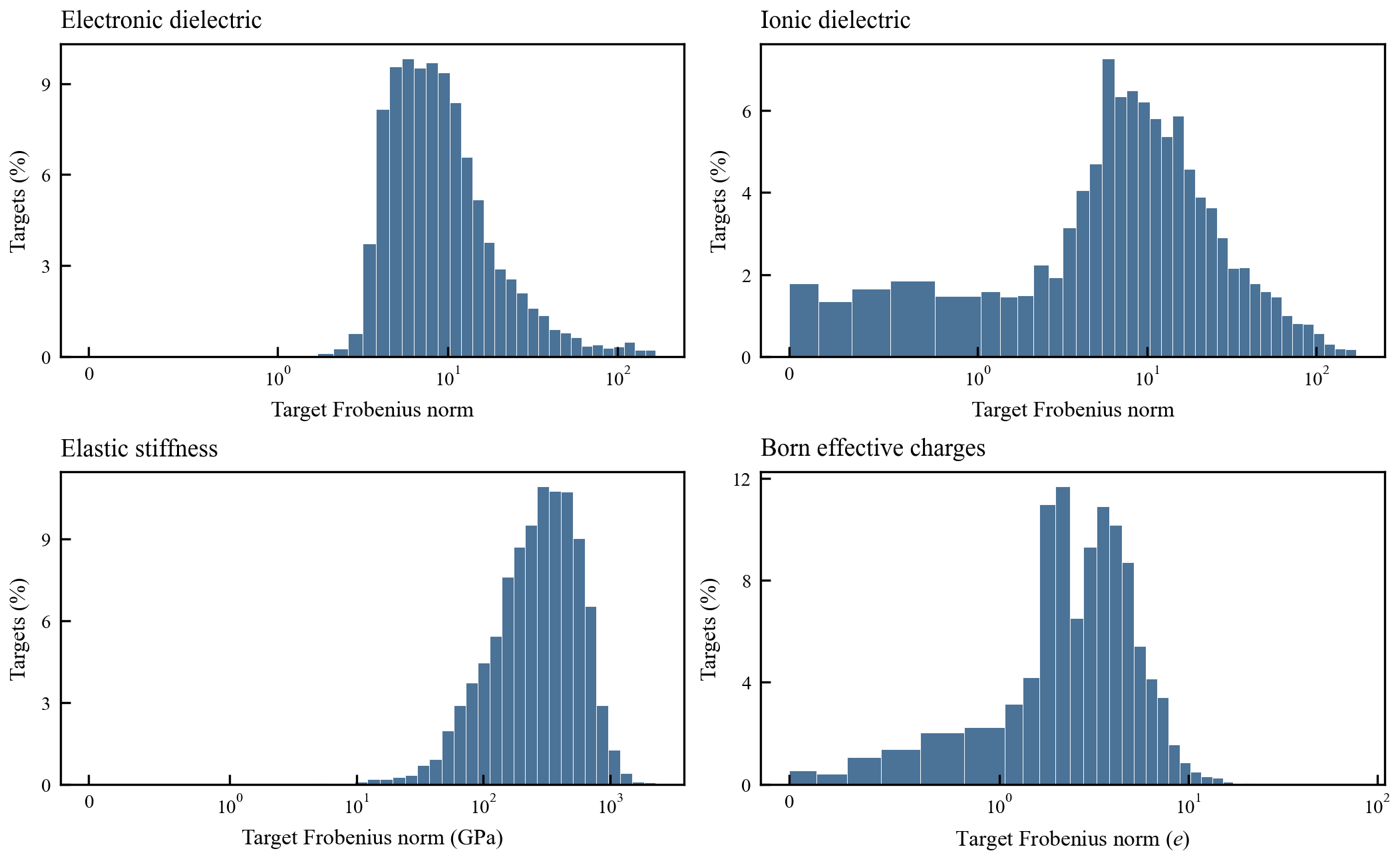}
\caption{Target Frobenius-norm distributions. Dielectric targets use their
\(3\times3\) tensors, elastic targets use the \(6\times6\) Voigt
matrices, and Born effective charges use individual atomic \(3\times3\)
tensors. Histogram heights give the percentage of targets in each bin;
the horizontal axes use symmetric logarithmic scales.}
\label{fig:source-5}
\end{figure}

Table~\ref{tab:dataset-statistics} reports unique elements and point groups, mean atoms per released cell, the atom-count range, and the mean and population standard deviation of target Frobenius norms. Dielectric norms use the \(3\times3\) matrices, elastic norms use the \(6\times6\) Voigt matrices in GPa, and BEC norms are computed per atomic \(3\times3\) tensor in \(e\). The dielectric and elastic statistics are computed on the processed JARVIS-DFT datasets described above. The phDOS target is described by its frequency grid, with tensor-norm statistics marked N/A. Figure~\ref{fig:source-5} visualizes the target Frobenius-norm distributions for the tensor tasks.

\begin{table}[htbp]
\centering
\caption{Composition, structure size, and target-norm statistics. Atom counts refer to the processed cells. Target-norm means and population standard deviations use full dielectric matrices, unweighted Voigt stiffness matrices, and individual atomic Born effective charge tensors, in their respective units. Tensor-norm statistics do not apply to phDOS.}
\label{tab:dataset-statistics}
\centering
\small
\setlength{\tabcolsep}{4pt}
\renewcommand{\arraystretch}{1.12}
\begin{tabularx}{\linewidth}{@{}>{\raggedright\arraybackslash}Xrrrr>{\raggedright\arraybackslash}Xrr@{}}
\toprule
\mbox{\footnotesize Dataset} & \mbox{\footnotesize Assigned crystals} & \mbox{\footnotesize Elements} & \mbox{\footnotesize Point groups} & \mbox{\footnotesize Mean atoms} & \mbox{\footnotesize Atom range} & \mbox{\footnotesize Target-norm mean} & \mbox{\footnotesize Target-norm SD} \\
\midrule
Electronic dielectric & 4,226 & 85 & 30 & 14.79 & 1--88 & 13.26 & 16.66 \\
Ionic dielectric & 4,549 & 84 & 30 & 14.81 & 1--88 & 15.69 & 19.89 \\
Elastic stiffness & 10,871 & 88 & 31 & 12.75 & 1--96 & 333.94 & 238.25 \\
Born effective charges & 4,557 & 84 & 30 & 14.64 & 1--88 & 3.53 & 2.83 \\
phDOS & 1,524 & 64 & 28 & 7.37 & 1--40 & N/A & N/A \\
\bottomrule
\end{tabularx}
\end{table}

\textbf{Graphs and input descriptors.} Static tensor tasks, BECs, and phDOS use periodic GMTNet graphs \citep{yan2024gmtnet} with an initial neighbor-search radius of 4 Å and the 16th-nearest-neighbor distance as the selection threshold. The search radius expands when needed, and all neighbors tied at that threshold are retained. Edges are canonicalized and represented in both directions, preserving the original atoms rather than reducing them to symmetry-equivalent representatives. The main tensor models use frozen 640-dimensional DPA atomic descriptors \citep{li2026dpa4, deepmodeling2026dpa4model}; the downstream backbone, experts, router scales, fusion, and readout are trained on the target task. For phDOS, we select an elemental-input GMTNet backbone using the official 92-dimensional elemental descriptors \citep{xie2018cgcnn} with a trainable projection to 128 channels.

\textbf{Training and selection.} Tensor models use the componentwise Huber objective described in Experimental Setup. The complete configuration records the evaluated component representation and weighting, batch size, optimizer, learning-rate schedule, regularization, and validation checkpoint rule. Shared modules in controlled comparisons use matched initial weights.

Architectural settings and task-specific readouts are given in \hyperref[network-architecture-and-hyperparameters]{Network Architecture and Hyperparameters}. The phDOS optimization settings are specified with its application results.

\section{Network Architecture and Hyperparameters}\label{network-architecture-and-hyperparameters}

\textbf{Shared encoder.} The implementation reuses GMTNet's atom embedding, two 128-channel single-head attention layers, and three equivariant tensor-product updates \citep{yan2024gmtnet}. Frozen DPA features \citep{li2026dpa4} retain signed even scalars and use the norm of each remaining irrep copy to form 640 invariant inputs per atom, followed by a trainable \(640\to128\) linear projection. The radial embedding evaluates 512 Gaussian basis functions, with centers spanning \([-4,0]\), at the transformed distance \(-0.75/r\); a \(512\to128\) linear map and Softplus produce edge features. The equivariant stack starts from 16 even scalar channels; its first two output layouts are \(16\times0e\oplus2\times1o\oplus2\times2e\) and \(16\times0e\oplus2\times1o\oplus2\times1e\oplus2\times2e\oplus2\times2o\). The third update produces the task carrier. Edge harmonics span \(0e\oplus1o\oplus2e\), and edge-conditioned tensor-product weights are generated by a \(128\to128\to n_{\mathrm{TP}}\) network with Softplus, where \(n_{\mathrm{TP}}\) is the number of tensor-product weights. Messages are averaged at receiving nodes. The first update has a residual connection. The encoder and downstream modules are optimized jointly while the pretrained DPA descriptors remain fixed.

\textbf{Shared Adapter.} Bias-free \(O(3)\)-equivariant linear maps connect the shared and expert carriers. The Adapter uses a single residual layer with a fully connected \(O(3)\) tensor product and edge harmonics through degree 2. For \(q_{ij}=r_{ij}/r_c\), its distance weight is an MLP \(1\to8\to1\) with SiLU, multiplied by the cosine envelope \(c(q)=(1+\cos\pi q)/2\) for \(0\le q\le1\) and zero otherwise. The cutoff is \(r_c=6\) Å. Incoming messages are summed and divided by the square root of the receiver degree, with a minimum denominator of one. A learned multiplier \(\tanh\zeta\), initialized at \(\zeta=0\), scales this message contribution before residual addition. The Adapter therefore begins as the identity on the projected features.

\textbf{Expert blocks and initialization.} A point-group expert contains two residual blocks in a fixed orthogonal subduction basis. Each block stores a dense \(d_e\times d_e\) matrix, projects it to a group-equivariant map by averaging over the point-group representation matrices, and projects its bias to the invariant subspace. Matrices use Xavier-uniform initialization \citep{glorot2010initialization} and biases start at zero. Trivial copies use SiLU. Each nontrivial copy \(\mathbf a_\mu\) uses the gate \(\mathbf a_\mu\,\operatorname{sigmoid}(a_\mu\|\mathbf a_\mu\|_2+b_\mu)\), with learned gain and bias initialized to one and zero. The identity-group expert is an identity map. Subduction matrices and group representations are fixed buffers shared across all structures assigned to the expert.

\textbf{Routing and fusion.} Each offline cover relation has one learned scale shared across its material-specific embeddings. We initialize \(\sigma_e\) to \(0.08\) Å, use the floor \(\sigma_{\min}=10^{-8}\) Å, and fix the across-chain temperature to \(\tau=1\). Routing residuals are root-mean-square matching distances in Å, computed from relative graph edge vectors within ordered species-pair blocks using minimum-cost bipartite assignment \citep{kuhn1955assignment} and minimized over admissible child embeddings. They are cached with the graph geometry; the positive scales remain trainable. Standard-frame transforms use a lattice polar decomposition \citep{higham1986polar} followed by crystallographic standardization \citep{togo2024spglib} and include inversion parity. The default fusion logit is \(\beta=-4\), giving \(\lambda=\operatorname{sigmoid}(-4)\) initially. HieraPG-SF instead concatenates the pooled even scalar channels of the projected expert mixture and shared features, applies one affine map, and uses Softplus for a positive crystal-dependent coefficient. Its weights start at zero and its bias is set to reproduce the same initial fusion coefficient.

\textbf{Task carriers and readouts.} Write \(\mathcal C_3=\bigoplus_{\ell=0}^{3}(V_{\ell,e}\oplus V_{\ell,o})\) and \(\mathcal E(s,t)=sV_{0,e}\oplus2V_{1,o}\oplus tV_{2,e}\oplus2V_{3,o}\oplus2V_{4,e}\). Their dimensions are 32 and \(s+5t+38\), respectively. The static tensor and BEC models use \(\mathcal E(8,2)\); phDOS widens the even scalar multiplicity. Table~\ref{tab:task-carriers} gives the implemented carrier layouts and output granularity.

\begin{table}[htbp]
\centering
\caption{Task-specific feature carriers and readouts. Shared and expert dimensions count all representation components, including multiplicities; expert dimensions follow the carrier expressions. The carrier notation \(\mathcal C_3\) and \(\mathcal E(s,t)\) is defined in the text; the readouts retain the target structure of each task.}
\label{tab:task-carriers}
\centering
\small
\setlength{\tabcolsep}{4pt}
\renewcommand{\arraystretch}{1.12}
\begin{tabularx}{\linewidth}{@{}>{\raggedright\arraybackslash}X>{\raggedright\arraybackslash}Xr>{\raggedright\arraybackslash}X>{\raggedright\arraybackslash}X@{}}
\toprule
\mbox{\footnotesize Task} & \mbox{\footnotesize Shared carrier} & \mbox{\footnotesize Shared dimension} & \mbox{\footnotesize Expert carrier} & \mbox{\footnotesize Readout} \\
\midrule
Static dielectric & \(\mathcal C_3\) & 32 & \(\mathcal E(8,2)\) (56) & Crystal-level \(3\times3\) tensor \\
Elastic stiffness & \(2\mathcal C_3\oplus V_{4,e}\) & 73 & \(\mathcal E(8,2)\) (56) & Crystal-level \(6\times6\) Voigt matrix \\
Born effective charges & \(\mathcal C_3\) & 32 & \(\mathcal E(8,2)\) (56) & Node-level \(0e\oplus1e\oplus2e\) \\
phDOS & \(\mathcal C_3\oplus31V_{0,e}\) & 63 & \(\mathcal E(32,2)\) (80) & 51 invariant spectral values \\
\bottomrule
\end{tabularx}
\end{table}

For static dielectric response and elasticity, the model retains GMTNet's response-derivative readouts \citep{yan2024gmtnet}: an electric-field-to-displacement map differentiated with respect to the auxiliary field, or a strain-to-stress map differentiated with respect to auxiliary strain. The crystal feature mask is applied before readout, followed by the task-specific adjustment of dependent tensor components. Elasticity uses the repository's cached Cartesian conversion and ordered equality adjustment, which retain the original readout and adjustment operations.

For BECs, the fused features retain their atom indices. A bias-free equivariant self connection and an edge tensor-product contribution produce \(0e\oplus1e\oplus2e\) coefficients at each atom. The edge term uses harmonics through degree 2, a \(1\to8\to1\) SiLU radial MLP, a 6 Å cosine envelope, and inverse-square-root degree normalization. Cartesian conversion produces all nine atomic tensor entries. The crystal-level tensor head is excluded from this prediction path.

For phDOS, only the 32 even scalar channels feed a \(32\to128\to51\) SiLU MLP, followed by Softplus and per-spectrum maximum normalization. This task uses the elemental projection and graph construction described in Experimental Setups.

\textbf{Controlled variants.} HieraPG-O3 replaces the finite-group blocks with two node-local \(O(3)\)-equivariant linear/gated residual blocks. The learned-routing comparison uses a 32-unit SiLU hidden layer applied to crystal-averaged invariant channel summaries. Uniform-routing and current-group-only variants retain the same feature carriers and readouts. Dense equivariant controls replace the expert bank and hierarchical router with always-active equivariant message passing, while retaining the shared backbone, Adapter, projection maps, fusion, and task readout.

\textbf{Dense control configurations.} The active-budget target is the training-set mean parameter count of the structurally selected experts and routing scales; the final budget check also includes the retained shared auxiliary modules. The stored-budget target is the complete trainable expert bank, excluding routing scales. Depth, hidden multiplicities, and gate width are selected with a relative budget discrepancy below 1\%.

The hidden carrier is \(m_0V_{0,e}\oplus m_1V_{1,o}\oplus m_2V_{2,e}\oplus m_3V_{3,o}\oplus m_4V_{4,e}\). Table~\ref{tab:dense-controls} specifies its multiplicities, the number of residual blocks, and the hidden width \(w_g\) of the invariant gating MLP.

\begin{table}[htbp]
\centering
\caption{Architectures of the capacity-matched dense equivariant controls. Active and stored budgets follow the definitions in the text. Hidden multiplicities list \(m_0,\ldots,m_4\) in angular-degree order from 0 through 4; \(w_g\) is the hidden width of the invariant gating network.}
\label{tab:dense-controls}
\centering
\small
\setlength{\tabcolsep}{4pt}
\renewcommand{\arraystretch}{1.12}
\begin{tabularx}{\linewidth}{@{}>{\raggedright\arraybackslash}X>{\raggedright\arraybackslash}Xr>{\raggedright\arraybackslash}Xr@{}}
\toprule
\mbox{\footnotesize Task} & \mbox{\footnotesize Budget} & \mbox{\footnotesize Residual blocks} & \mbox{\footnotesize Hidden multiplicities} & \mbox{\footnotesize Gate width \(w_g\)} \\
\midrule
Electronic dielectric & Active & 4 & \((16,4,4,4,4)\) & 141 \\
Electronic dielectric & Stored & 3 & \((72,18,18,18,18)\) & 123 \\
Ionic dielectric & Active & 2 & \((32,8,8,8,8)\) & 133 \\
Ionic dielectric & Stored & 3 & \((72,18,18,18,18)\) & 123 \\
Elastic stiffness & Active & 7 & \((8,2,2,2,2)\) & 94 \\
Elastic stiffness & Stored & 3 & \((72,18,18,18,18)\) & 123 \\
\bottomrule
\end{tabularx}
\end{table}

All branches use the external carrier \(\mathcal E(8,2)\) and equivariant input/output projections when the hidden multiplicities differ. Each residual block uses a fully connected \(O(3)\) tensor product with edge harmonics through degree 2, a radial MLP \(1\to8\to1\) with SiLU, a 6 Å cosine cutoff, and inverse-square-root degree normalization. Copywise root-mean-square magnitudes and signed even scalars feed a gating MLP with one SiLU hidden layer of width \(w_g\) and sigmoid outputs. A bias-free equivariant linear map and a learned \(\tanh\) residual gain complete the block; the gain is initialized to zero. The branch projections are included in the dense parameter budget.

\Needspace{30\baselineskip}
\section{Additional Results}\label{additional-results}
\begingroup
\setlength{\intextsep}{6pt}

\subsection{Frobenius-Error Distributions}\label{frobenius-error-distributions}

Figure~\ref{fig:source-6} shows the Frobenius-error distributions for the tensor prediction tasks.

\begin{figure}[!htb]
\centering
\includegraphics[width=\linewidth,height=0.70\textheight,keepaspectratio]{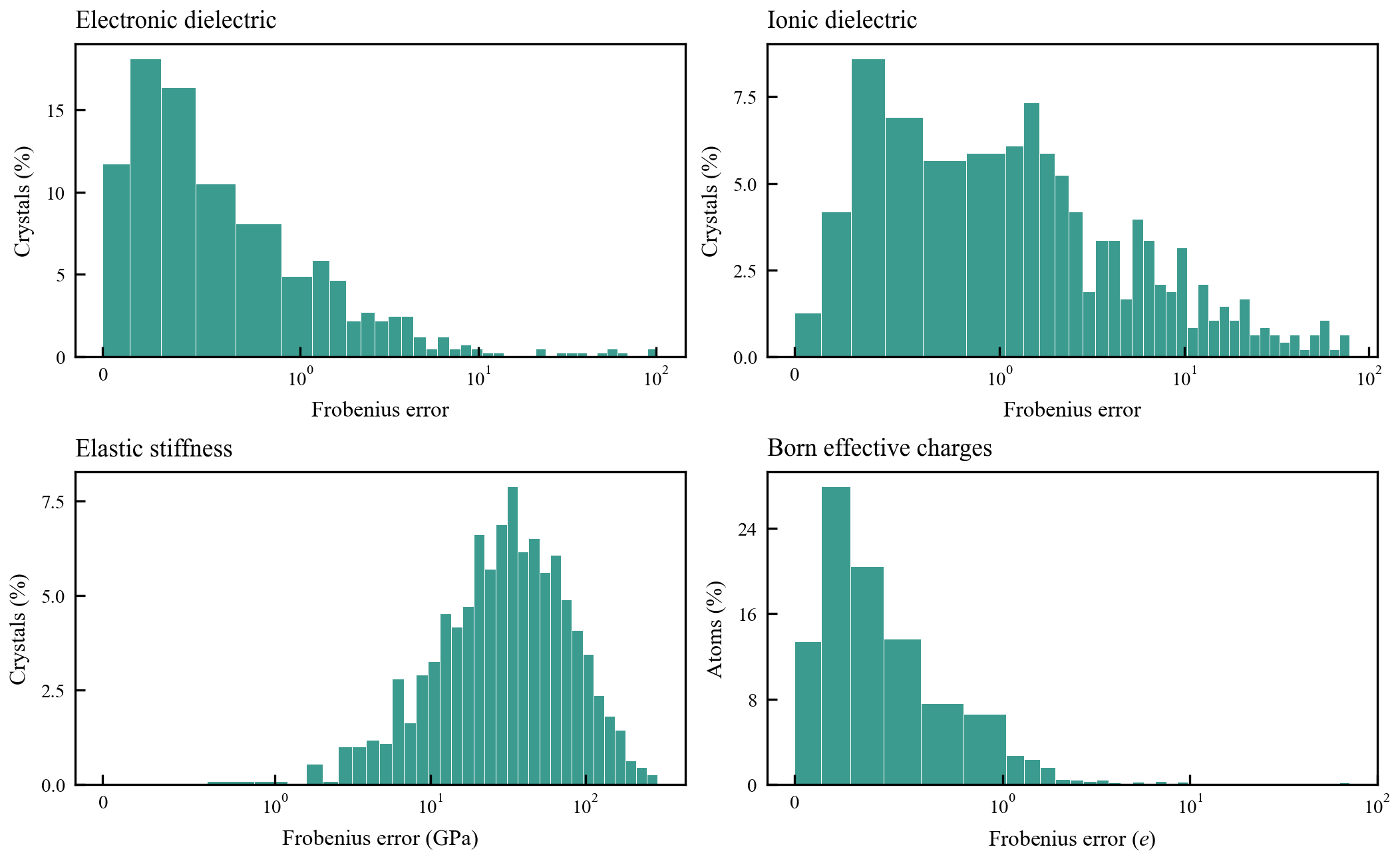}
\caption{Frobenius-error distributions for the tensor tasks. Electronic
dielectric, ionic dielectric, and elastic stiffness errors are measured
per crystal; Born effective charge errors are measured per atom.
Histogram heights give the percentage of crystals or atoms in each bin,
with symmetric logarithmic horizontal axes.}
\label{fig:source-6}
\end{figure}

\subsection{Additional Parity Plots}\label{additional-parity-plots}

Figure~\ref{fig:additional-parity} shows electronic dielectric and Born effective charge predictions, with componentwise \(R^2\) values of 0.72 and 0.89 in the two panels, respectively. These plots complement the elastic parity comparison in the main text.

\begin{figure}[H]
\centering
\includegraphics[width=0.85\linewidth,keepaspectratio]{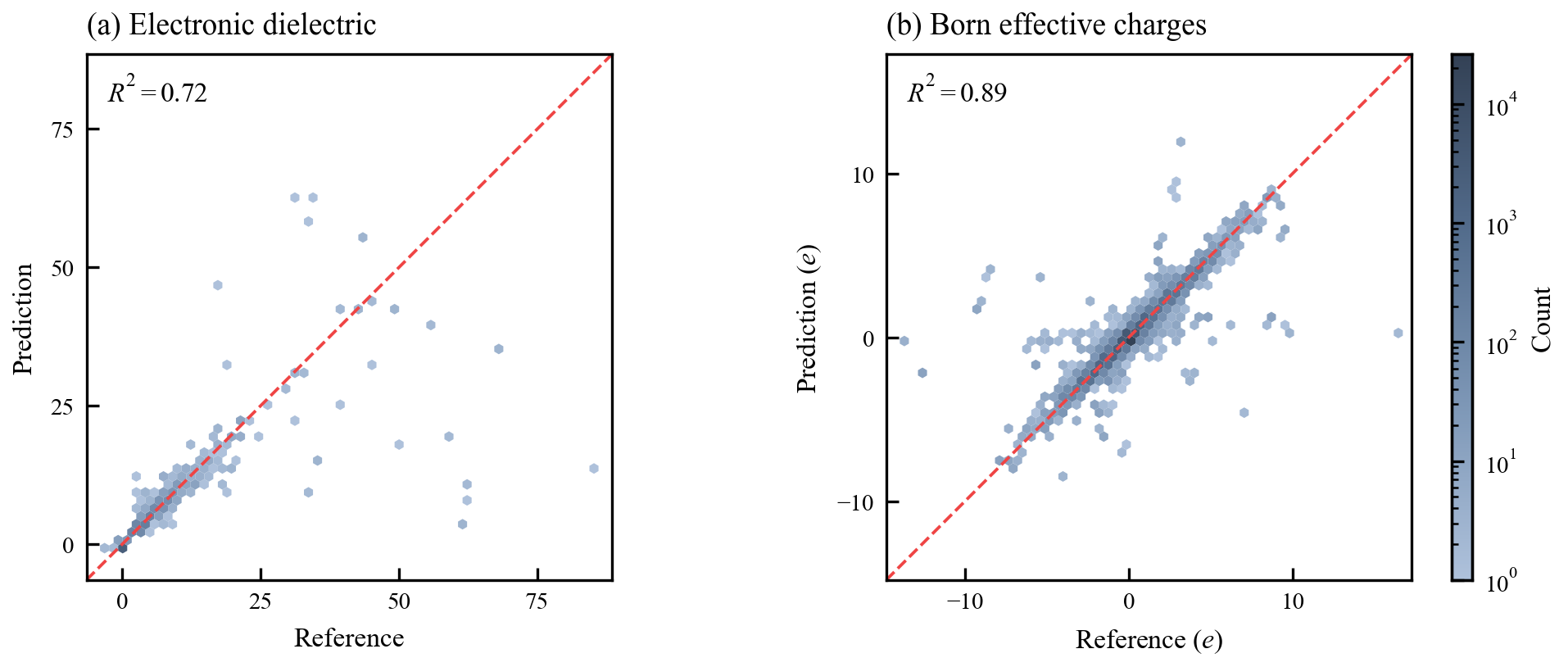}
\caption{Componentwise parity for (a) electronic dielectric tensors and
(b) Born effective charges. The dashed diagonals indicate equality between
prediction and reference. Hexagonal-bin counts use a shared logarithmic
color scale, indicated by the Count colorbar. Born effective charges are
shown in \(e\).}
\label{fig:additional-parity}
\end{figure}
\endgroup

\subsection{Comparison with DPA-Input Baselines}\label{dpa-input-dielectric-comparison}

Table~\ref{tab:dpa-dielectric-performance} compares HieraPG with MEGNet, ETGNN, GMTNet, and CEITNet using frozen DPA descriptors on the same 409-crystal electronic dielectric test set. DPA+GMTNet is the Backbone variant in Table~\ref{tab:ablations}.

\begin{table}[H]
\centering
\begin{minipage}{0.65\linewidth}
\caption{Electronic dielectric tensor prediction with DPA-input baselines. MAE and FNorm are dimensionless; lower values are better. Best and second-best values are shown in bold and underlined, respectively.}
\label{tab:dpa-dielectric-performance}
\centering
\small
\setlength{\tabcolsep}{8pt}
\renewcommand{\arraystretch}{1.12}
\begin{tabular}{@{}lrr@{}}
\toprule
Model & \mbox{MAE \(\downarrow\)} & \mbox{FNorm \(\downarrow\)} \\
\midrule
DPA+MEGNet & 0.56 & 3.06 \\
DPA+ETGNN & \underline{0.52} & \underline{2.64} \\
DPA+GMTNet & \underline{0.52} & 2.85 \\
DPA+CEITNet & 0.55 & 2.96 \\
\midrule
HieraPG (ours) & \textbf{0.47} & \textbf{2.56} \\
\bottomrule
\end{tabular}
\end{minipage}
\end{table}

HieraPG achieves an MAE of 0.47, compared with 0.52 for both DPA+ETGNN and DPA+GMTNet, a 9.62\% reduction. Its FNorm of 2.56 is 3.03\% lower than the 2.64 of DPA+ETGNN and 10.18\% lower than the 2.85 of DPA+GMTNet. Compared with DPA+CEITNet, MAE and FNorm decrease by 14.55\% and 13.51\%, respectively. These gains show that HieraPG retains its advantage when the competing models also receive pretrained DPA descriptors.

\subsection{Ionic Dielectric Performance}\label{ionic-dielectric-performance}

\begin{table}[H]
\centering
\caption{Ionic dielectric tensors. MAE denotes mean absolute error, and FNorm measures error on the full, dimensionless relative dielectric matrix. \(\mathrm{EwT}_{25}\), \(\mathrm{EwT}_{10}\), and \(\mathrm{EwT}_{5}\) are percentages of predictions within the corresponding relative-error thresholds; lower MAE and FNorm and higher EwT are better.}
\label{tab:ionic-performance}
\centering
\small
\setlength{\tabcolsep}{4pt}
\renewcommand{\arraystretch}{1.12}
\begin{tabularx}{\linewidth}{@{}>{\raggedright\arraybackslash}Xrrrrr@{}}
\toprule
\mbox{\footnotesize Model} & \mbox{\footnotesize MAE \(\downarrow\)} & \mbox{\footnotesize FNorm \(\downarrow\)} & \mbox{\footnotesize \(\mathrm{EwT}_{25}\) (\%) \(\uparrow\)} & \mbox{\footnotesize \(\mathrm{EwT}_{10}\) (\%) \(\uparrow\)} & \mbox{\footnotesize \(\mathrm{EwT}_{5}\) (\%) \(\uparrow\)} \\
\midrule
GMTNet & \underline{1.22} & \underline{6.77} & \underline{41.09} & \underline{13.84} & \underline{5.87} \\
HieraPG & \textbf{1.11} & \textbf{6.04} & \textbf{43.19} & \textbf{16.56} & \textbf{6.29} \\
\bottomrule
\end{tabularx}
\end{table}

Table~\ref{tab:ionic-performance} favors HieraPG in all five ionic dielectric metrics. MAE is 1.11, a 9.02\% reduction relative to GMTNet, and FNorm is 6.04, a 10.78\% reduction. \(\mathrm{EwT}_{25}\), \(\mathrm{EwT}_{10}\), and \(\mathrm{EwT}_{5}\) reach 43.19\%, 16.56\%, and 6.29\%; their gains over GMTNet are 2.10, 2.72, and 0.42 percentage points, respectively.

\subsection{Phonon Density of States}\label{phonon-density-of-states}

We extend HieraPG to invariant spectral prediction using a task-specific elemental-input backbone and scalar readout.

\textbf{Task and data.} We use the Mat2Spec phonon density-of-states (phDOS) benchmark \citep{kong2022mat2spec}, comprising 1,524 crystals with the official fixed training/validation/test split of 1,220/152/152. The repository loader preserves the released structure order and saved split indices from the \href{https://data.caltech.edu/records/y7nkc-g8k29}{official data archive} \citep{gregoire2022dosdata}, with checksums binding structures, labels, and material identifiers. All 1,524 records are retained. Each target contains 51 uniformly spaced frequency bins from 0 to 1,000 cm\(^{-1}\), at 20 cm\(^{-1}\) intervals, and is divided by its own maximum for MaxNorm training. The dataset contains 64 elements and 28 point groups, with 7.37 atoms per cell on average and a range of 1--40 atoms. We use an elemental-input GMTNet backbone for this task, combining the official 92-dimensional elemental descriptors \citep{xie2018cgcnn} with a trainable \(92\to128\) projection and the periodic nearest-neighbor graph specified in Experimental Setups.

\textbf{Readout and training.} The readout acts on the 32 even scalar channels of the fused crystal representation. A \(32\to128\to51\) scalar head with Softplus followed by per-spectrum maximum normalization (MaxNorm) produces the invariant spectrum. The model trains for 200 epochs with batch size 8 and mean squared error (MSE) on MaxNorm spectra, using AdamW \citep{loshchilov2019adamw} with weight decay \(10^{-5}\) and a learning rate decreasing from \(10^{-3}\) to \(10^{-5}\). Checkpoint selection minimizes validation MAE at epochs \(>100\).

\textbf{Evaluation and comparisons.} We compare HieraPG with the published E3NN \citep{chen2021phdos}, GATGNN \citep{louis2020gatgnn}, and Mat2Spec \citep{kong2022mat2spec} results under the MaxNorm-MSE setting, using the reference scores reported in \citep[Table 1]{kong2022mat2spec}. Our method uses the selected elemental-input backbone throughout. MAE and MSE are evaluated on MaxNorm spectra. Wasserstein distance measures the displacement of spectral mass along the physical frequency axis after each spectrum is normalized to unit mass \citep{villani2009transport}. The \(R^2\) score is computed by flattening the test spectra and frequency bins.

\begin{table}[htbp]
\centering
\caption{Phonon density of states. Models are evaluated under the MaxNorm-MSE setting. MAE and MSE are evaluated on per-spectrum maximum-normalized targets, and \(R^2\) is computed across test spectra and frequency bins. WD is the Wasserstein distance in cm\(^{-1}\) after unit-mass normalization. Arrows indicate the preferred metric direction.}
\label{tab:phdos-performance}
\centering
\small
\setlength{\tabcolsep}{4pt}
\renewcommand{\arraystretch}{1.12}
\begin{tabularx}{\linewidth}{@{}>{\raggedright\arraybackslash}Xrrrr@{}}
\toprule
\mbox{\footnotesize Model} & \mbox{\footnotesize MAE \(\downarrow\)} & \mbox{\footnotesize MSE \(\downarrow\)} & \mbox{\footnotesize \(R^2\) \(\uparrow\)} & \mbox{\footnotesize WD (cm\(^{-1}\)) \(\downarrow\)} \\
\midrule
E3NN & \textbf{0.09} & \textbf{0.03} & 0.56 & \underline{39.00} \\
GATGNN & \underline{0.11} & \underline{0.04} & 0.45 & 44.00 \\
Mat2Spec & \textbf{0.09} & \textbf{0.03} & \textbf{0.63} & \textbf{33.00} \\
HieraPG & \textbf{0.09} & \textbf{0.03} & \underline{0.58} & \underline{39.00} \\
\bottomrule
\end{tabularx}
\end{table}

\emph{Baseline source: \citep[Table 1]{kong2022mat2spec}.}

\begin{figure}[!htb]
\centering
\includegraphics[width=\linewidth,height=0.70\textheight,keepaspectratio]{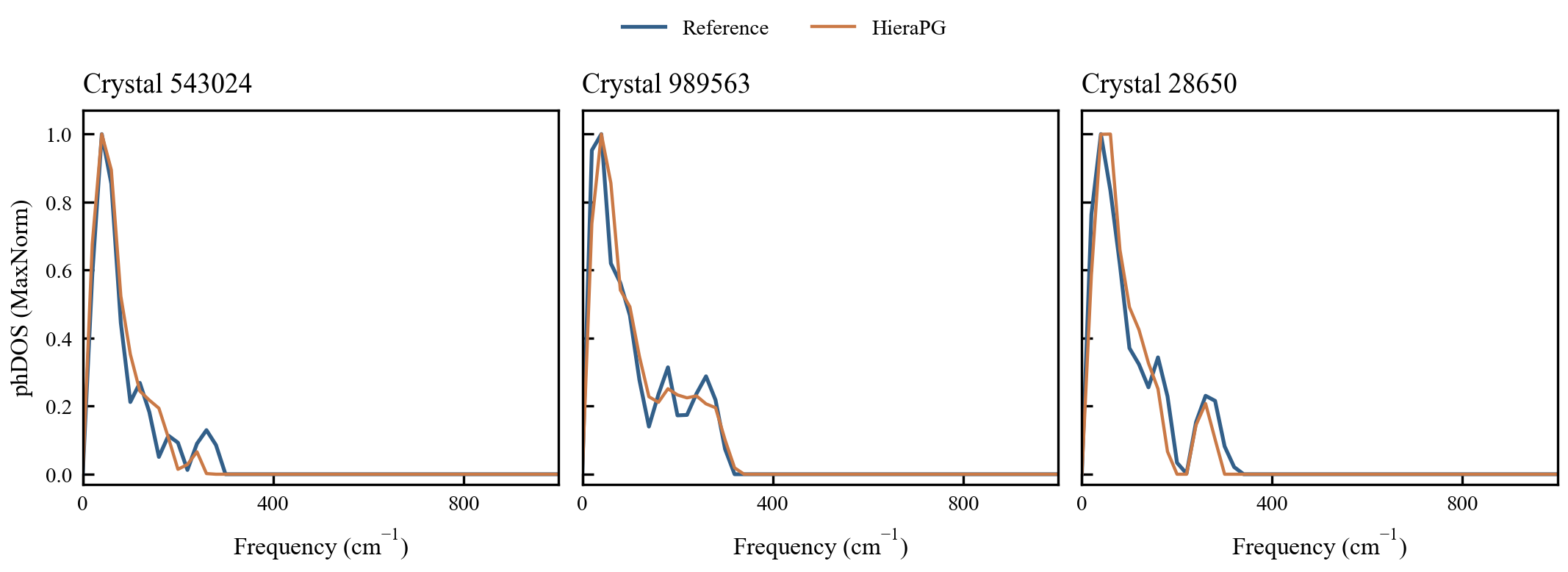}
\caption{Reference and predicted phDOS for crystals 543024, 989563, and 28650.}
\label{fig:source-7}
\end{figure}

HieraPG's MAE of 0.09 and MSE of 0.03 match the lowest reported values of E3NN and Mat2Spec in Table~\ref{tab:phdos-performance}. These errors are 18.18\% and 25.00\% lower than GATGNN, respectively. Wasserstein distance is 39.00 cm\(^{-1}\), matching E3NN and 11.36\% below GATGNN; \(R^2=0.58\) also exceeds E3NN (0.56) and GATGNN (0.45). Examples are shown in Figure~\ref{fig:source-7}.

\subsection{Extended Ablation Studies}\label{extended-ablation-studies}

We extend the architectural comparisons to ionic dielectric prediction to examine whether the same design choices benefit this response. Table~\ref{tab:ionic-ablations} uses the variants defined in the main text. HieraPG gives MAE 1.11 and FNorm 6.04, the lowest values among the tested variants.

\begin{table}[htbp]
\centering
\begin{minipage}{0.70\linewidth}
\caption{Ablation studies on ionic dielectric tensors. Group rows identify point-group feature resolution, hierarchical sharing, routing, and shared-expert fusion. Variants follow the definitions used in the main text. MAE denotes mean absolute error; FNorm is the mean Frobenius error. Both metrics are dimensionless.}
\label{tab:ionic-ablations}
\centering
\footnotesize
\setlength{\tabcolsep}{3pt}
\renewcommand{\arraystretch}{1.12}
\begin{tabularx}{\linewidth}{@{}>{\raggedright\arraybackslash}Xrr@{}}
\toprule
\mbox{\footnotesize Model} & \mbox{\footnotesize MAE \(\downarrow\)} & \mbox{\footnotesize FNorm \(\downarrow\)} \\
\midrule
\multicolumn{3}{@{}l@{}}{\emph{Point-Group Feature Resolution}} \\
\addlinespace[2pt]
Backbone & 1.23 & 6.70 \\
Dense (active) & 1.18 & 6.44 \\
Dense (stored) & 1.17 & 6.47 \\
\midrule
\multicolumn{3}{@{}l@{}}{\emph{Hierarchical Sharing}} \\
\addlinespace[2pt]
CurrentPG & 1.19 & 6.48 \\
\midrule
\multicolumn{3}{@{}l@{}}{\emph{Geometry-Conditioned Routing}} \\
\addlinespace[2pt]
Learned-\(O(3)\) & 1.21 & 6.64 \\
HieraPG-O3 & 1.21 & 6.64 \\
HieraPG-uniform & 1.17 & 6.41 \\
\midrule
\multicolumn{3}{@{}l@{}}{\emph{Shared-Expert Fusion}} \\
\addlinespace[2pt]
HieraPG-SF & \underline{1.15} & \underline{6.31} \\
\midrule
HieraPG (ours) & \textbf{1.11} & \textbf{6.04} \\
\bottomrule
\end{tabularx}
\end{minipage}
\end{table}

We first remove the expert branch (Backbone) to examine its contribution beyond the shared equivariant representation. Relative to Backbone, the full model has 9.76\% lower MAE and 9.85\% lower FNorm, supporting the combination of shared features and point-group-specific transformations.

We then replace the expert bank and router with Dense (active), matched to the training-set mean active auxiliary-parameter budget, to separate expert organization from added capacity. HieraPG reduces MAE by 5.93\% and FNorm by 6.21\%, indicating that symmetry-based organization improves prediction at a comparable active budget.

We next use Dense (stored) to assess the same organization against the full stored expert-bank capacity, excluding routing scales. HieraPG has 5.13\% lower MAE and 6.65\% lower FNorm than this always-active dense branch.

Restricting execution to the detected group (CurrentPG) isolates the contribution of ancestor sharing. Access to ancestor experts reduces MAE by 6.72\% and FNorm by 6.79\%, showing that transformations shared along the hierarchy complement current-group specialization.

We also assign equal weights to the admissible experts (HieraPG-uniform) to test the value of geometry-conditioned aggregation. Conditioning the weights on geometry lowers MAE by 5.13\% and FNorm by 5.77\%, supporting the use of structural information to select among symmetry resolutions.

To isolate the choice of expert transformations, we replace the point-group experts with \(O(3)\)-equivariant experts while retaining hierarchical routing (HieraPG-O3). Point-group experts reduce MAE by 8.26\% and FNorm by 9.04\% relative to this control, supporting transformations adapted to crystal symmetry.

With the \(O(3)\) expert bank fixed, we compare hierarchical routing with learned invariant weights (Learned-\(O(3)\)) to examine the aggregation rule. Both variants give MAE 1.21 and FNorm 6.64. The full point-group model has lower errors than both controls, reinforcing the preceding expert-type comparison.

Finally, we make fusion structure-conditioned (HieraPG-SF) to test whether a crystal-dependent coefficient improves the shared--expert combination. The learned constant coefficient gives 3.48\% lower MAE and 4.28\% lower FNorm. Together with its elastic advantage in the main text, this result supports the compact fusion used by HieraPG.

\FloatBarrier
\subsection{Expert Utilization Analysis}\label{expert-utilization-analysis}

We analyze the final routing coefficients \(\alpha_H(M)\) of a trained electronic dielectric model, keeping its parameters fixed throughout the analysis. The learned routing scales and cached geometric residuals determine the coefficients for each crystal. The full collection contains 4,226 crystals across the disjoint training, validation, and test partitions; the test partition contains 409 crystals. The two populations cover 30 and 27 input point groups, respectively.

For an input point group \(g\), let \(\mathcal D_g\) contain the analyzed crystals whose detected point group is \(g\). Each cell in Figure~\ref{fig:expert-utilization} is the crystal-weighted mean
\paperdisplay{
\overline{\alpha}_{g,H}=\frac{1}{|\mathcal D_g|}\sum_{M\in\mathcal D_g}\alpha_H(M).
}
Expert columns use the 32 crystallographic point groups, ordered by the registry's conventional point-group numbering. Input groups follow the same order, and groups absent from the analyzed population are masked in gray. We aggregate contributions from repeated occurrences of an expert across chains into its final coefficient before computing the mean. The current-group weight is \(\alpha_{G_M}(M)\), and the combined ancestor weight is
\paperdisplay{
A(M)=\sum_{H\in\mathcal A(M)\setminus\{G_M\}}\alpha_H(M).
}
Both statistics use the normalized coefficients within the expert mixture, with one equal contribution per crystal. Table~\ref{tab:expert-utilization-statistics} summarizes their distributions across the full collection and the test partition.

\begin{table}[!htbp]
\centering
\caption{Routing-weight statistics for the frozen electronic dielectric model. Current and Ancestors report mean routing weights in percent. The final column counts crystals whose combined ancestor weight exceeds 50\%.}
\label{tab:expert-utilization-statistics}
\small
\setlength{\tabcolsep}{6pt}
\renewcommand{\arraystretch}{1.12}
\begin{tabular}{@{}lrrrrr@{}}
\toprule
Population & Crystals & PGs & Current (\%) & Ancestors (\%) & \mbox{\(A(M)>50\%\)} \\
\midrule
All partitions & 4,226 & 30 & 33.87 & 66.13 & 3,165 \\
Test & 409 & 27 & 35.78 & 64.22 & 298 \\
\bottomrule
\end{tabular}
\end{table}

Ancestor experts receive the majority of the routing weight in 3,165 full-collection crystals and 298 test crystals. Their median combined weights are 75.42\% and 71.40\%, respectively. Cross-group reuse is also visible at the expert level: the \(6/mmm\) expert receives mean weights of 62.37\% from 91 crystals in \(6mm\), 67.23\% from 54 crystals in \(\overline{6}m2\), and 48.08\% from 484 crystals in \(\overline{3}m\). These shared transformations provide a common processing path for related symmetry classes while retaining structure-dependent mixtures of the available experts.

\FloatBarrier
\subsection{Inference Efficiency}\label{inference-efficiency}

We measure GPU forward time per structure on the electronic dielectric test set using an NVIDIA RTX 5090 with batch size 64. The point-group experts add computation to the shared GMTNet backbone, while HieraPG's 4.51 ms per structure remains below ETGNN's 4.68 ms. More importantly, we prioritize prediction accuracy over inference speed, as the inference time is already in the millisecond range. For example, at 5 ms per structure, a collection of 381,000 stable structures discovered by GNoME \citep{merchant2023scaling} would require only 31.75 minutes of model forward computation on one GPU, which is acceptable for materials filtering.

\FloatBarrier
\section{Parallel Execution}\label{parallel-execution}

\textbf{Batching by expert.} Crystals are collated as disconnected periodic graphs, preserving their node-to-crystal membership. The shared encoder and Adapter process the collated nodes once, and the adapted features are transformed to their crystal standard frames. For each point group in the union of the batch's active expert sets, we concatenate the assigned nodes into one expert batch, evaluate that expert, and restore the output frame. Crystal-level tasks then use a segmented mean; BEC prediction retains the node outputs. Thus, a point-group expert is evaluated once per batch even when it occurs on several chains or serves several crystals.

\textbf{Vectorized chain aggregation.} Material-specific chain indices and expert destinations are stored as immutable execution plans. Padded chain arrays evaluate the within-chain weights with cumulative products and combine their contributions with indexed addition. Multiple occurrences of an expert collapse into one coefficient \(\alpha_H(M)\). The expert mixture is formed before the shared bias-free output projection, using its linearity to apply that projection once. Geometric frame representation matrices are reused through a cache of at most 8,192 entries, keyed by frame, carrier, device, and dtype. Copywise gates of equal dimension and transformation type are evaluated together. Learned scales, feature values, and their gradients are recomputed on each forward pass.

\textbf{CUDA scheduling.} The crystal-level implementation runs shared encoding and global pooling on a dedicated CUDA stream while preparing routing weights and frame matrices on the caller stream. An event recorded after node encoding allows the Adapter to start as soon as its input features are ready. Independent point-group expert batches, frame restoration, and segmented pooling are dispatched to reusable expert-specific streams. The caller waits for all expert outputs and shared features before weighted fusion and readout. Stream dependencies and tensor lifetimes are recorded explicitly, and autograd propagates through the same computation graph. The BEC implementation similarly dispatches independent expert batches after its shared node encoding and restores their outputs before node-level fusion. All execution takes place on one GPU; the serial path uses the same modules and learned parameters.

\section{Parameter Counts}\label{parameter-counts}

We count the trainable downstream parameters of the evaluated HieraPG checkpoints, including the GMTNet backbone, learned input projection, Adapter, experts, router, fusion, and task readout. The frozen DPA encoder, fixed representation matrices, and geometric caches are excluded. We report both the stored count and the structurally active count averaged over training crystals.

Let \(P_{\mathrm{shared}}\) denote the trainable parameters outside the expert bank and hierarchical router, \(P_H\) the parameters of expert \(H\), and \(\mathcal E(M)\) the distinct cover-relation identifiers used by crystal \(M\). With stored expert bank \(\mathcal H\) and router edge bank \(\mathcal E_{\mathrm{bank}}\), the counts are
\paperdisplay{\begin{gathered}
P_{\mathrm{stored}}=P_{\mathrm{shared}}+
\sum_{H\in\mathcal H}P_H+|\mathcal E_{\mathrm{bank}}|, \\
P_{\mathrm{active}}(M)=P_{\mathrm{shared}}+
\sum_{H\in\mathcal A(M)}P_H+|\mathcal E(M)|.
\end{gathered}}
Each training crystal receives equal weight in the mean, including for atom-resolved BEC prediction. Shared modules, experts, and cover edges repeated across chains are counted once per crystal, and activation is determined by legal routing support rather than the magnitude of the learned coefficient. For the stored dense parameterization, a two-block point-group expert with carrier dimension \(d_e\) and \(c_H\) irreducible copies contains \(2(d_e^2+d_e+2c_H)\) parameters; the identity-group bypass contains none. This counts the learned dense matrices, biases, and copy-gate parameters. The constant fusion coefficient contributes one parameter; structure-conditioned fusion with \(m_0\) even scalar channels contributes \(2m_0+1\). The task readout is included in \(P_{\mathrm{shared}}\). Dense controls use the same counting boundary, with their branch parameters always active.

Table~\ref{tab:parameter-counts} reports checkpoint parameter counts in thousands (K). The active fraction is the mean active count divided by the stored count.

\begin{table}[htbp]
\centering
\caption{Stored and mean active downstream trainable parameters, in thousands (K). The active fraction is the training-crystal mean active count divided by the stored count. The frozen DPA encoder, fixed representation buffers, and geometric caches are excluded.}
\label{tab:parameter-counts}
\centering
\small
\setlength{\tabcolsep}{4pt}
\renewcommand{\arraystretch}{1.12}
\begin{tabularx}{\linewidth}{@{}>{\raggedright\arraybackslash}Xrrr@{}}
\toprule
\mbox{\footnotesize Task} & \mbox{\footnotesize Stored (K)} & \mbox{\footnotesize Mean active (K)} & \mbox{\footnotesize Active / stored (\%)} \\
\midrule
Electronic dielectric & 942.18 & 789.63 & 83.81 \\
Ionic dielectric & 942.18 & 791.51 & 84.01 \\
Elastic stiffness & 956.29 & 782.25 & 81.80 \\
Born effective charges & 942.10 & 791.59 & 84.02 \\
phDOS & 1,172.71 & 816.19 & 69.60 \\
\bottomrule
\end{tabularx}
\end{table}

The four tensor models each store 203.18K expert parameters, while phDOS uses 410.02K to accommodate its wider scalar carrier. Each hierarchical router stores 80 learned edge scales. Across tasks, the mean active total is 69.60--84.02\% of the stored total, and only 13.07--25.96\% of the expert parameters are active on average. The hierarchy therefore retains symmetry-specific capacity across the full expert bank while using a smaller parameter set per crystal on average.

\section{Construction of Basis Transformation Matrices}\label{construction-of-basis-transformation-matrices}

We construct an orthogonal change of basis for every registered point group \(H\) and expert carrier \(\mathcal V_e\). The construction resolves real point-group irreducible copies within each original \(O(3)\) copy and retains their source labels. All resulting copies are included, giving a square transformation over the complete carrier. The matrix depends on the point group and carrier layout and is fixed during training; the structure-dependent frame \(R_M\) is handled separately.

\textbf{Registered group actions.} The point-group registry supplies finite-group operations \(F_h\) in fractional coordinates. To obtain an orthogonal Cartesian realization, form
\paperdisplay{\begin{gathered}
K_H=\sum_{h\in H}F_h^{\mathsf T}F_h, \\
C_H^{\mathsf T}C_H=K_H, \\
Q_h=C_HF_hC_H^{-1},
\end{gathered}}
where \(C_H\) is obtained from a Cholesky factorization \citep{horn2013matrix}. The group law gives \(F_h^{\mathsf T}K_HF_h=K_H\), so \(Q_h^{\mathsf T}Q_h=I\) \citep{serre1977representations}. The implementation applies a numerical polar orthogonalization \citep{higham1986polar} to each \(Q_h\), retaining its determinant. The same real-harmonic and parity conventions as the shared carrier then give the restricted representation
\paperdisplay{
T_{\ell,p}(h)=\rho_{\ell,p}(Q_h)
\in\mathbb R^{n_\ell\times n_\ell},
\quad n_\ell=2\ell+1.
}
In the full-carrier notation, \(\rho_e(h)\) uses the same Cartesian operation \(Q_h\). Each source copy is processed independently in the declared carrier order, including repeated copies of the same \((\ell,p)\).

\textbf{Decomposition through the symmetric commutant.} Fix one source copy and abbreviate its representation by \(T(h)\). We use an ordered basis of real symmetric test matrices: first \(E_{aa}\) in coordinate order, then \(E_{ab}+E_{ba}\) for \(a<b\) in lexicographic order, where \(E_{ab}\) has a single unit entry. For each test matrix \(A_j\), compute the symmetrized group average
\paperdisplay{\begin{gathered}
Z_j=\operatorname{sym}\!\left[
\frac1{|H|}\sum_{h\in H}T(h)A_jT(h)^{\mathsf T}
\right], \\
\operatorname{sym}(Z)=\tfrac12(Z+Z^{\mathsf T}).
\end{gathered}}
Each \(Z_j\) is symmetric and commutes with every \(T(h)\) \citep{serre1977representations}. Starting from the full source space with basis \(B=I_{n_\ell}\), we refine the current invariant blocks. For a block with orthonormal columns \(B\), diagonalize its compressed operator,
\paperdisplay{
B^{\mathsf T}Z_jB=V\Lambda V^{\mathsf T}.
}
For each cluster \(\nu\) of equal eigenvalues, the columns of \(BV_\nu\) span an invariant subspace. Indeed, the compressed operator commutes with the restricted action \(D_B(h)=B^{\mathsf T}T(h)B\), so its eigenspaces are preserved by that action. The construction replaces the block by these subspaces and continues through the ordered test matrices.

\textbf{Real irreducibility criterion.} To determine whether a block is fully resolved, define its symmetric commutant
\paperdisplay{
\mathcal K_B=
\left\{X=X^{\mathsf T}:
XD_B(h)=D_B(h)X\text{ for all }h\in H\right\}.
}
Its dimension is computed as the rank of the vectorized group averages of a symmetric matrix basis on the block. This spans \(\mathcal K_B\) because group averaging maps symmetric matrices onto the symmetric commutant. A real orthogonal representation is irreducible exactly when \(\dim\mathcal K_B=1\) \citep{serre1977representations}. To see this, a proper invariant subspace would yield a commuting orthogonal projector independent of the identity. Conversely, a nonscalar symmetric commuting matrix would have distinct invariant eigenspaces and yield a proper decomposition. The implementation stops when the current test matrix produces no further split and every block satisfies this criterion; the criterion is also checked on all final blocks.

\textbf{Deterministic bases and copy ordering.} Eigenspaces are represented by their orthogonal projectors,
\paperdisplay{
P_\nu=BV_\nu V_\nu^{\mathsf T}B^{\mathsf T}.
}
For each projector, we scan its columns in coordinate order and apply modified Gram--Schmidt \citep{horn2013matrix} against previously accepted vectors. Residuals with norm at most the construction tolerance are discarded. Each accepted vector is normalized, and its sign is fixed by making its largest-magnitude coordinate positive, using the first coordinate in a tie. This selects a basis from the projector rather than from the eigensolver's choice of vectors within a degenerate eigenspace.

Within a source copy, blocks are sorted by dimension, then by their character signature \((\operatorname{tr}D_B(h))_{h\in H}\) in registry operation order, and finally by their flattened projector entries. Character and projector entries are rounded to eight decimal places for this ordering. The outer ordering retains the original carrier term and source-copy order. Each output block records its source label, source-copy index, angular degree, component interval, and character signature. Thus equivalent point-group types retain their distinct origins, while the expert's group-averaged linear maps can learn compatible couplings between them.

\textbf{Assembly and matrix convention.} Let \(r\) index the original \(O(3)\) copies, \(B_{r,\nu}\) the local orthonormal bases obtained above, and \(J_r\) the embedding of source copy \(r\) into the full carrier. Concatenating the embedded bases gives
\paperdisplay{\begin{gathered}
B_H=\left[J_rB_{r,\nu}\right]_{r,\nu}
\in\mathbb R^{d_e\times d_e}, \\
B_H^{\mathsf T}B_H=I,
\end{gathered}}
and the corresponding point-group action is
\paperdisplay{
D_H(h)=B_H^{\mathsf T}\rho_e(h)B_H
=\bigoplus_{r,\nu}D_{r,\nu}(h).
}
The implementation stores the column-basis matrix \(B_H\). For a batch of row features \(X\), subduction and restoration are \(X_H=XB_H\) and \(X=X_HB_H^{\mathsf T}\). In the column-vector notation used in the paper, the same transformation is
\paperdisplay{\begin{gathered}
S_H=B_H^{\mathsf T}, \\
\mathbf a=S_H\mathbf u, \\
\mathbf u=S_H^{-1}\mathbf a, \\
S_H\rho_e(h)=D_H(h)S_H.
\end{gathered}}
This is the orthogonal subduction matrix used by the experts and by the equivariance proof. For example, restricting the even degree-2 carrier to the cubic point group \(m\bar3m\) produces one two-dimensional block and one three-dimensional block, jointly retaining all five source coordinates.

\textbf{Numerical settings and reuse.} Construction uses float64 and tolerance \(\epsilon=5\times10^{-7}\). Adjacent sorted eigenvalues are assigned to the same cluster when
\paperdisplay{
\left|\lambda_i-\lambda_{i-1}\right|
\le\epsilon\max\{1,|\lambda_i|,|\lambda_{i-1}|\}.
}
The symmetric-commutant rank calculation uses \(\epsilon\) as both absolute and relative tolerance. Each final block is checked for invariance through
\paperdisplay{
\max_{h\in H}
\left\|T(h)B-BD_B(h)\right\|_{\max}
\le10\epsilon,
}
where \(\|\cdot\|_{\max}\) is the largest absolute entry. The complete plan also checks orthogonality with absolute and relative tolerance \(\epsilon\) and verifies that its component intervals cover the carrier contiguously. A checksum records the carrier layout, block metadata, and matrix entries rounded to twelve decimal places; this rounding applies to the checksum, while computation uses the constructed matrix. The transformation and transformed group representations are stored as fixed expert buffers and cast to the feature device and dtype when applied. They are reused across structures and introduce no trainable parameters.

\section{Proof of Equivariance}\label{proof-of-equivariance}

We first establish equivariance within each point-group expert and then prove covariance of the complete predictor under rotations and reflections. The analysis concerns orthogonal changes of Cartesian coordinates for the same ordered lattice representation. Geometric metadata, including crystallographic readout constraints, follow the corresponding coordinate transformation. All feature vectors below are columns, and the equalities are understood in exact arithmetic.

\subsection{Point-Group Equivariance of the Experts}\label{point-group-equivariance-of-the-experts}

Fix a crystallographic point group \(H\subset O(3)\). Let \(\rho_e\) be the orthogonal representation on the expert carrier, and let \(S_H\) be its orthogonal subduction matrix. In the symmetry-adapted basis,
\paperdisplay{
D_H(h)=S_H\rho_e(h)S_H^{-1}
=\bigoplus_{\mu}D_{H,\mu}(h),
\quad h\in H,
}
where \(\mu\) indexes individual irreducible copies, including multiplicities. Each \(D_{H,\mu}(h)\) is orthogonal.

\begin{proposition}[equivariance of a point-group expert]\label{prop:pg-equivariance}
For every choice of its trainable parameters, the two-block expert \(\Psi_H\) satisfies
\paperdisplay{
\Psi_H(D_H(h)\mathbf a)=D_H(h)\Psi_H(\mathbf a),
\quad h\in H.
}
Consequently, its expression in the common carrier, \(\Phi_H=S_H^{-1}\circ\Psi_H\circ S_H\), obeys \(\Phi_H(\rho_e(h)\mathbf u)=\rho_e(h)\Phi_H(\mathbf u)\).
\end{proposition}

\begin{proof}
Consider one block and its group-averaged parameters,
\paperdisplay{\begin{gathered}
\overline W_H=\frac1{|H|}\sum_{q\in H}D_H(q)W_HD_H(q)^{\mathsf T}, \\
\overline{\mathbf b}_H=\frac1{|H|}\sum_{q\in H}D_H(q)\mathbf b_H.
\end{gathered}}
Left multiplication by any \(h\in H\) permutes the elements of \(H\). Therefore,
\paperdisplay{
\begin{aligned}
D_H(h)\overline W_HD_H(h)^{\mathsf T}
&=\frac1{|H|}\sum_{q\in H}D_H(hq)W_HD_H(hq)^{\mathsf T}
=\overline W_H,\\
D_H(h)\overline{\mathbf b}_H
&=\frac1{|H|}\sum_{q\in H}D_H(hq)\mathbf b_H
=\overline{\mathbf b}_H.
\end{aligned}
}
Thus the affine map \(\mathbf z\mapsto\overline W_H\mathbf z+\overline{\mathbf b}_H\) is \(H\)-equivariant. It remains to verify the nonlinearity. A trivial one-dimensional copy has \(D_{H,\mu}(h)=1\), so SiLU commutes with its action. For a nontrivial copy, the implemented gate has the form
\paperdisplay{
\gamma_\mu(\mathbf z)
=\mathbf z\,\operatorname{sigmoid}
\left(a_\mu\|\mathbf z\|_2+b_\mu\right).
}
Orthogonality gives \(\|D_{H,\mu}(h)\mathbf z\|_2=\|\mathbf z\|_2\), and hence
\paperdisplay{
\gamma_\mu(D_{H,\mu}(h)\mathbf z)
=D_{H,\mu}(h)\gamma_\mu(\mathbf z).
}
This argument also covers nontrivial one-dimensional copies, whose action can change the sign. The direct sum of these copywise nonlinearities, the residual addition, and composition of the two blocks all preserve equivariance. Conjugating by \(S_H\) proves the common-carrier statement. The identity-group bypass satisfies the same relation directly.
\end{proof}

The proposition also removes an expert's dependence on a change of standard frame within its own point group. For \(h\in H\), replacing a frame \(R\) by \(hR\) gives
\paperdisplay{
\rho_e(hR)^{-1}\Phi_H\!\left(\rho_e(hR)\mathbf u\right)
=\rho_e(R)^{-1}\Phi_H\!\left(\rho_e(R)\mathbf u\right).
}

\subsection{Covariance of the Standard Frame}\label{covariance-of-the-standard-frame}

Let \(Q\in O(3)\) act on the crystal by \(P\mapsto QP\) and \(L\mapsto QL\). The implementation uses the row-lattice matrix \(B=L^{\mathsf T}\) and its left polar decomposition
\paperdisplay{\begin{gathered}
B=SU, \\
S=(BB^{\mathsf T})^{1/2}, \\
U=S^{-1}B\in O(3).
\end{gathered}}
Since the lattice is nonsingular, this decomposition is unique \citep{higham1986polar}. Under \(Q\), the row lattice becomes \(B'=BQ^{\mathsf T}\), so
\paperdisplay{\begin{gathered}
S'=\left(BQ^{\mathsf T}QB^{\mathsf T}\right)^{1/2}=S, \\
U'=UQ^{\mathsf T}.
\end{gathered}}
The polar-frame atomic positions are also unchanged: \(U'Q\mathbf p_i=U\mathbf p_i\). Crystallographic standardization therefore receives the same lattice, positions, and species, and returns the same standardization rotation \(R_S\) in the fixed crystallographic setting. The complete input-to-standard map is \(R_M=R_SU\).

\begin{lemma}[standard-frame covariance]\label{lem:frame-covariance}
The resulting frame satisfies
\paperdisplay{
R_{Q\cdot M}Q=R_M,
\quad Q\in O(3).
}
\end{lemma}

\begin{proof}
Substituting \(U'=UQ^{\mathsf T}\) yields \(R_{Q\cdot M}Q=R_SUQ^{\mathsf T}Q=R_SU\). The argument includes \(\det Q=-1\): \(U\) and \(R_M\) are orthogonal matrices with their determinants retained, and the carrier uses the full parity-aware representation \(\rho_e\).
\end{proof}

\subsection{Invariance of Hierarchical Routing}\label{invariance-of-hierarchical-routing}

The periodic graph is unchanged as an indexed graph by an orthogonal transformation: edge lengths and species are preserved, while each edge vector satisfies \(\mathbf d_j'=Q\mathbf d_j\). This applies to both radius-based graphs and nearest-neighbor graphs that retain distance ties. Express the vectors in the standard frame as \(\mathbf z_j=R_M\mathbf d_j\). Lemma~\ref{lem:frame-covariance} gives
\paperdisplay{
\mathbf z_j'=R_{Q\cdot M}Q\mathbf d_j=\mathbf z_j.
}
For an added parent operation \(q\) and an ordered species-pair block \(E_{ab}\), the assignment cost is
\paperdisplay{
\min_{\pi\in\operatorname{Sym}(E_{ab})}
\sum_{j\in E_{ab}}
\left\|q\mathbf z_j-\mathbf z_{\pi(j)}\right\|_2^2.
}
The vectors, species blocks, and admissible parent/child embeddings are identical in the common standard frame. Thus every assignment cost, its minimum, the mean over added operations, and the minimum over child embeddings are unchanged. Relabeling atoms or edges only permutes the assignment problem's rows and columns and preserves its optimum.

\begin{lemma}[invariant routing coefficients]\label{lem:routing-invariance}
With consistent standard-frame group identifiers and geometric metadata,
\paperdisplay{\begin{gathered}
r_e(Q\cdot M)=r_e(M), \\
E_e(Q\cdot M)=E_e(M), \\
\alpha_H(Q\cdot M)=\alpha_H(M).
\end{gathered}}
\end{lemma}

\begin{proof}
The matching argument proves the first equality. The learned scale \(\sigma_e\) is a scalar parameter shared by the same cover relation, so \(E_e=(r_e/\sigma_e)^2\) is invariant. Within-chain products and across-chain softmax weights are functions only of these invariant energies and the fixed chain topology. Their sums defining \(\alpha_H\) are therefore invariant as well.
\end{proof}

\subsection{\texorpdfstring{End-to-End \(O(3)\) Equivariance}{End-to-End O(3) Equivariance}}\label{end-to-end-o3-equivariance}

Let \(\rho_g\) denote the shared-carrier representation. Atomic attributes are invariant inputs carried with their atoms. The shared encoder and Adapter use equivariant tensor products, scalar functions of distances, and permutation-compatible aggregation. In particular, spherical harmonics obey \(Y_\ell(Q\widehat{\mathbf d})=\rho_{\ell,(-1)^\ell}(Q)Y_\ell(\widehat{\mathbf d})\), and the tensor-product maps intertwine these representations. Distance-dependent weights, degree normalization, and residual scalar coefficients are invariant. The equivariant linear maps \(L_{\mathrm{in}}\) and \(L_{\mathrm{out}}\) are intertwiners. Consequently,
\paperdisplay{\begin{gathered}
\mathbf h_i(Q\cdot M)=\rho_g(Q)\mathbf h_i(M), \\
\mathbf u_i(Q\cdot M)=\rho_e(Q)\mathbf u_i(M).
\end{gathered}}

\begin{theorem}[covariance of the fused representation]\label{thm:fused-covariance}
The node-level fused representation satisfies \(\mathbf f_i(Q\cdot M)=\rho_g(Q)\mathbf f_i(M)\) for every \(Q\in O(3)\). Its crystal mean obeys the same transformation law.
\end{theorem}

\begin{proof}
Using \(\Phi_H=S_H^{-1}\circ\Psi_H\circ S_H\), write the restored expert output as
\paperdisplay{
\mathbf e_{i,H}(M)
=\rho_e(R_M)^{-1}\Phi_H\!\left(\rho_e(R_M)\mathbf u_i(M)\right).
}
Lemma~\ref{lem:frame-covariance} and the representation law yield
\paperdisplay{
\begin{aligned}
\mathbf e_{i,H}(Q\cdot M)
&=\rho_e(R_MQ^{\mathsf T})^{-1}
\Phi_H\!\left(\rho_e(R_MQ^{\mathsf T})\rho_e(Q)\mathbf u_i(M)\right)\\
&=\rho_e(Q)\rho_e(R_M)^{-1}
\Phi_H\!\left(\rho_e(R_M)\mathbf u_i(M)\right)\\
&=\rho_e(Q)\mathbf e_{i,H}(M).
\end{aligned}
}
Combining this identity with Lemma~\ref{lem:routing-invariance} shows that the expert mixture transforms by \(\rho_e(Q)\). The output map satisfies \(L_{\mathrm{out}}\rho_e(Q)=\rho_g(Q)L_{\mathrm{out}}\). The constant fusion coefficient is invariant. In HieraPG-SF, the coefficient is computed only from pooled \(0e\) channels, which are invariant, so it is invariant too. Therefore,
\paperdisplay{
\begin{aligned}
\mathbf f_i(Q\cdot M)
&=\rho_g(Q)\mathbf h_i(M)
+\lambda(M)L_{\mathrm{out}}
\sum_H\alpha_H(M)\rho_e(Q)\mathbf e_{i,H}(M)\\
&=\rho_g(Q)\mathbf f_i(M).
\end{aligned}
}
Mean pooling commutes with a common linear representation, proving the crystal-level statement. Point-group equivariance governs each expert in its crystallographic frame, while standard-frame transport establishes covariance under an external orthogonal change of coordinates.
\end{proof}

\textbf{Task readouts and geometric constraints.} Let \(r_{t,M}\) be the task readout before crystallographic adjustments and \(\rho_t\) its output representation. The subscript includes the graph geometry used by the BEC head; crystal-level heads depend only on the pooled carrier. For node outputs, carrier and output actions are applied sitewise. The readout satisfies
\paperdisplay{
r_{t,Q\cdot M}(\rho_g(Q)\mathbf v)=\rho_t(Q)r_{t,M}(\mathbf v).
}
For static dielectric response, the electric-field-to-displacement map is jointly equivariant in the carrier and auxiliary vector field; differentiating this map with respect to the field gives the second-order tensor transformation law. The elastic head similarly differentiates an equivariant strain-to-stress map, yielding a rank-four tensor. These maps are linear in their auxiliary field or strain, so their derivatives do not depend on the evaluation value of that auxiliary input. BEC tensor products and their Cartesian conversion are intertwiners. The phDOS head acts on invariant scalars, and its scalar nonlinearities and maximum normalization preserve invariance.

Crystallographic feature masks and dependent-component adjustments are geometric inputs. Denote them by \(P_M\) on the shared carrier and \(C_{t,M}\) on the output. Their coordinate transformation rules are
\paperdisplay{
\begin{aligned}
P_{Q\cdot M}&=\rho_g(Q)P_M\rho_g(Q)^{-1},\\
C_{t,Q\cdot M}&=\rho_t(Q)C_{t,M}\rho_t(Q)^{-1}.
\end{aligned}
}
Equivalently, they can be specified in the crystallographic standard frame and transported by
\paperdisplay{
\begin{aligned}
P_M&=\rho_g(R_M)^{-1}P_M^{\mathrm{std}}\rho_g(R_M),\\
C_{t,M}&=\rho_t(R_M)^{-1}C_{t,M}^{\mathrm{std}}\rho_t(R_M).
\end{aligned}
}
This defines how component relations follow a change of Cartesian frame. The component adjustment can be an ordered sequence of linear operations; the proof uses its transformation rule rather than an idempotence assumption. Tasks without these adjustments use identity operators.

\begin{corollary}[end-to-end predictor]\label{cor:end-to-end-equivariance}
Under the geometric transformation rules above, the complete predictor \(F_t(M)=C_{t,M}r_{t,M}(P_M\mathbf f(M))\) satisfies
\paperdisplay{
F_t(Q\cdot M)=\rho_t(Q)F_t(M),\quad Q\in O(3).
}
\end{corollary}

\begin{proof}
Theorem~\ref{thm:fused-covariance}, the readout's intertwining property, and the transformation rules give
\paperdisplay{
\begin{aligned}
F_t(Q\cdot M)
&=\rho_t(Q)C_{t,M}\rho_t(Q)^{-1}
r_{t,Q\cdot M}\!\left(\rho_g(Q)P_M\mathbf f(M)\right)\\
&=\rho_t(Q)C_{t,M}r_{t,M}\!\left(P_M\mathbf f(M)\right)\\
&=\rho_t(Q)F_t(M).
\end{aligned}
}
The same calculation applies sitewise to node outputs.
\end{proof}

For a second-order output, this is \(\widehat T'=Q\widehat TQ^{\mathsf T}\). For elastic stiffness, the Cartesian tensor obeys
\paperdisplay{
\widehat C'_{abcd}
=\sum_{i,j,k,l}Q_{ai}Q_{bj}Q_{ck}Q_{dl}\widehat C_{ijkl}.
}
Its Voigt matrix is the encoding of this transformed tensor in the stated index convention. The phDOS prediction is invariant.

\textbf{Atomic permutations.} If an atom relabeling maps \(i\) to \(\pi(i)\), the graph and node attributes undergo the same relabeling. Shared message passing, node-local expert maps, and edge aggregation commute with this operation. The routing costs are unchanged by the induced edge permutations, and structure-level coefficients are shared across atoms. Consequently, crystal-level outputs are invariant to atom order, and atom-resolved outputs satisfy
\paperdisplay{
\widehat{\mathbf y}_{\pi(i)}\!\left(Q\cdot(\pi\cdot M)\right)
=\rho_t(Q)\widehat{\mathbf y}_i(M),
}
with the geometric metadata relabeled and transformed consistently. This covers all nine BEC components, including the antisymmetric part represented by \(1e\).

\end{document}